\documentclass[aip,jcp,reprint]{revtex4-2}

\usepackage{amsmath,amssymb}
\usepackage{graphicx}
\usepackage{physics}
\usepackage{bm}
\usepackage{xcolor}
\usepackage{dsfont}

\newcommand{\eqn}[1]{Eq.~(\ref{#1})}

\newcommand{\eqnn}[2]{Eqs.~(\ref{#1}) and (\ref{#2})}

\begin{document}
\title{Matsubara Quantum Instanton Theory}

\author{J. Amira Geuther}
\email{amira.geuther@phys.chem.ethz.ch}
\affiliation{Yusuf Hamied Department of Chemistry, University of Cambridge, Lensfield Road, CB2 1EW Cambridge, UK}
\affiliation{Institute of Molecular Physical Science, ETH Zürich, 8093 Zürich, Switzerland}

\author{Jeremy O. Richardson}
\affiliation{Institute of Molecular Physical Science, ETH Zürich, 8093 Zürich, Switzerland}

\author{Stuart C. Althorpe}
\affiliation{Yusuf Hamied Department of Chemistry, University of Cambridge, Lensfield Road, CB2 1EW Cambridge, UK}
\date{\today}

\begin{abstract}
By applying Matsubara dynamics to the short-time limit of a quantum flux autocorrelation function, we derive a new `Matsubara quantum instanton' (MQI) approximation to the thermal reaction rate which rigorously includes anharmonicity into instanton theory and reduces to conventional semiclassical instanton theory in the steepest-descent limit.
A key step in the derivation is the analytic continuation of the Matsubara phase, which justifies the heuristic `Im $F$' derivation of instanton theory by showing that the rate is dominated by a phase space `tube' of imaginary flux circulating around the instanton, projected from the anharmonic fluctuations that surround it. The MQI rate recovers the ring-polymer transition-state theory (RP-TST) rate at the instanton crossover temperature, and corrects  RP-TST at lower temperatures by multiplying it by a simple prefactor. Thus MQI combines the advantages of both RP-TST and standard instanton theory by correctly describing the deep-tunnelling regime as well as including anharmonicity. Numerical tests on symmetric and asymmetric Eckart barriers, as well as for the full-dimensional H + H$_2$ and H + CH$_4$ reactions, show that MQI yields good agreement with exact quantum and benchmark MCTDH results and does not suffer from the problems of the original quantum instanton method for asymmetric barriers.
\end{abstract}
\maketitle

\section{Introduction}

There are a variety of powerful methods for calculating approximate quantum reaction rates which are based on imaginary-time path integrals.\cite{miller_quantum_1974,coleman_fate_1977,richardson_ring-polymer_2009,craig_chemical_2005,craig_refined_2005,wolynes_quantum_1981,gillanQuantumSimulation1987,gillan_quantum-classical_1987,voth_rigorous_1989,cao_unified_1996,mills_generalized_1997,jang_lithium_1998,siebrand_proton_1999,jang_relationship_2000,miller_quantum_2003,liu_simple_2009,kryvohuz_semiclassical_2011,kastner_theory_2014,richardson_perspective_2018,pollak_personal_2024,marklandNuclearQuantum2018,althorpe_path-integral_2021,litman_ipi_2024,steffen_caracal_2023,london_dlpoly_2024,other_rate_methods_note,suleimanov_chemical_2016} These methods account, rigorously, for quantum effects in Boltzmann statistics, but not in the dynamics.
These purely static quantum effects have been found\cite{sun_semiclassical_1998,miller_quantum_dynamics_2005,suleimanov_chemical_2016} to account for the majority of zero-point energy and tunnelling effects in large numbers of reactions, especially direct reactions, but also reactions that can be split into statistically decoupled direct steps.\cite{li_ring-polymer_2014,suleimanov_insertion_2014,suleimanov_chemical_2016,nunez-reyes_combined_2018}

\begin{figure}
    \centering
    \includegraphics[width=0.5\linewidth]{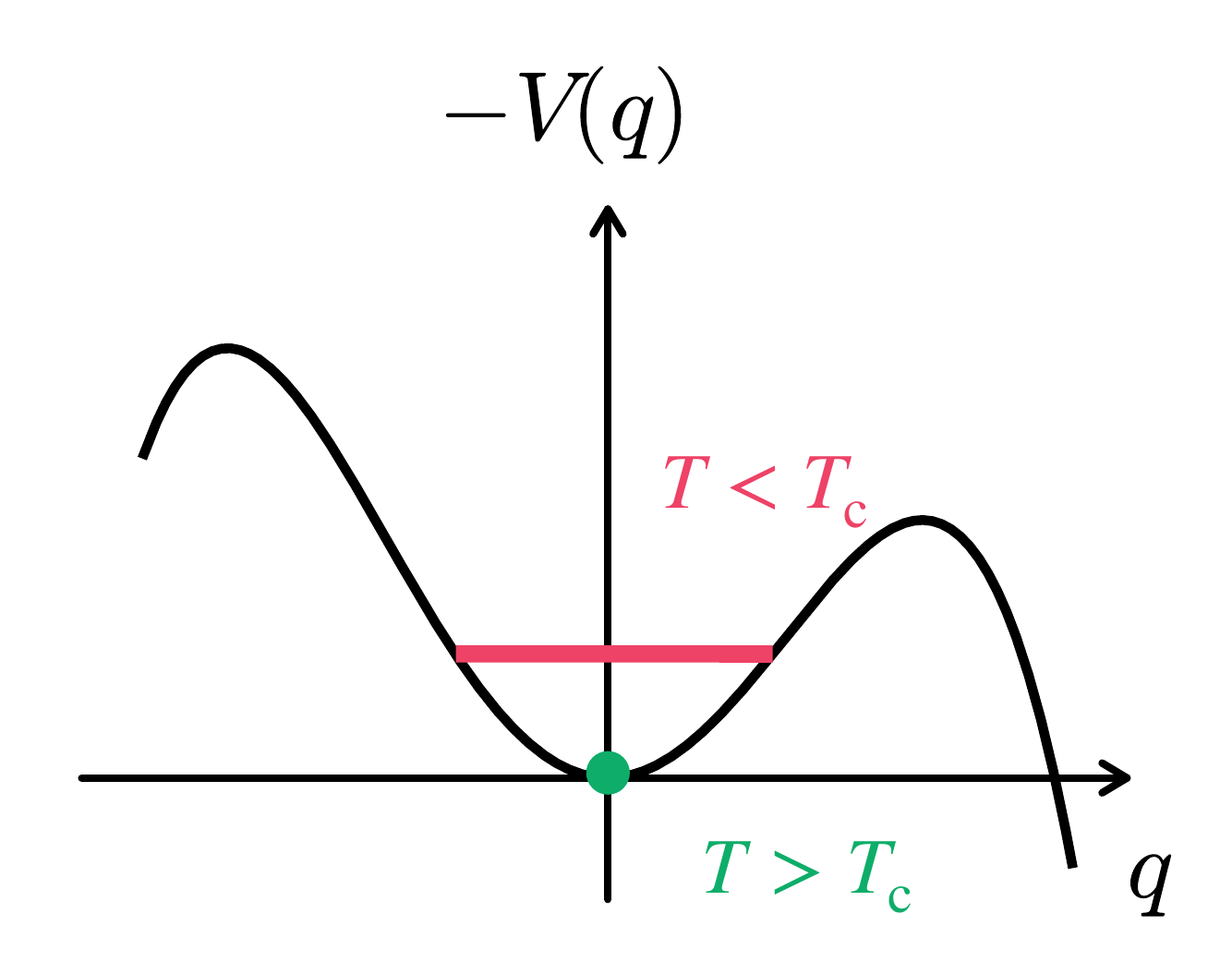}
    \caption{Stationary action solutions of the path integral on the inverted potential: In the shallow-tunnelling regime above the crossover temperature, the only solution is the collapsed path at the bottom of the inverted potential (shown in green). Below crossover, a non-trivial solution exists. This is the instanton (shown in pink), a periodic orbit in imaginary time of length $\beta\hbar$. In the deep-tunnelling regime, the path integral is dominated by this path and fluctuations around it.}
    \label{fig:instorbit}
\end{figure}

The path integrals give insight into the nature of tunnelling, which is reflected by the geometry of the saddle points on the `ring-polymer potential' (i.e.\ the discretised imaginary-time action, where the `beads' represent  replicas of the system). The picture is particularly simple for those gas-phase and gas-surface reactions that classically are controlled by a single reaction barrier (Fig.~\ref{fig:instorbit}): At temperatures above a `crossover temperature' $T_c$, the ring-polymer saddle collapses to a single point on the barrier top; tunnelling then results from quantum thermal fluctuations around this point, the harmonic approximation of which gives Wigner's tunnelling correction. At temperatures below $T_c$, however, the saddle  delocalises into a periodic orbit on the inverted barrier: this orbit is often referred to as the `instanton'. We can loosely refer to these two regimes as `shallow' and `deep' tunnelling respectively.\cite{richardson_ring-polymer_2009,fang_simultaneous_2017}
 
 In this article, we focus on improving the accuracy of path-integral rate methods for gas-phase reactions in the deep-tunnelling regime. A versatile method that can compute such rates (which also works for condensed-phase reactions, and above crossover) is ring-polymer molecular dynamics (RPMD), which resembles classical molecular dynamics in an extended phase space formed of the ring-polymer beads and a set of fictitious momenta.\cite{craig_quantum_2004,craig_chemical_2005,craig_refined_2005,collepardo-guevara_proton_2008,collepardo-guevara_bimolecular_2009,suleimanov_bimolecular_2011,menzeleev_direct_2011,habershon_ring-polymer_2013,suleimanov_rpmdrate_2013,meng_ring-polymer_2016,li_first-principles_2023,li_unified_2025} Because RPMD satisfies quantum detailed balance, one can apply classical rate theory within the extended phase space to obtain a dividing-surface-independent reaction rate, which is a lower bound to a ring-polymer transition-state theory (RP-TST) rate, obtained from the instantaneous flux through an optimal dividing surface. RP-TST is also a quantum transition-state theory: for smooth dividing surfaces invariant under imaginary-time translation, the RP-TST rate is obtained from the exact \(t\to0_+\) limit of an appropriate quantum flux-side correlation function.\cite{hele_derivation_2013,althorpe_derivation_2013} 
 However, as the temperature is lowered, both RPMD and RP-TST tend to become less accurate in their treatment of tunnelling.\cite{richardson_ring-polymer_2009,perez-de-tudela_stress_2014}

 There is, however, an older path-integral approach for computing such reaction rates, which we will refer to as `instanton theory'.\cite{coleman_fate_1977,miller_quantum_1974,richardson_ring-polymer_2009,pollak_semiclassical_1998,andersson_comparison_2009,goumans_hydrogen-atom_2010,rommel_locating_2011,richardson_derivation_2016,meisner_reaction_2016,beyer_quantum_2016,fang_robust_2024} On the one hand, this theory typically gives more accurate rates than RP-TST at sufficiently low temperatures.\cite{richardson_ring-polymer_2009} It also has the nice property of being asymptotic to the exact quantum rate in the semiclassical limit ($\hbar\to0$ at fixed $\beta\hbar$), which is not satisfied in general by RP-TST.\cite{lawrence_semiclassical_2024,dusek_perturbatively_2026} On the other hand, instanton theory makes a harmonic approximation to the fluctuations around the instanton and thus neglects the anharmonicity included in RP-TST. In fact, instanton theory is closely related to a steepest-descent version of RP-TST, the two rate expressions being related by\cite{richardson_ring-polymer_2009}
  \begin{equation}\label{one}
k_\text{inst} = \alpha k^\text{SD}_\text{RP-TST}.%
\end{equation}
The factor $\alpha$  equals unity at crossover, then typically increases with decreasing temperature for symmetric reaction barriers, and decreases for asymmetric barriers. At temperatures close to $T_c$, both $k_\text{inst}$ and $k^\text{SD}_\text{RP-TST}$ give poor estimates of the rate, since the instanton and classical saddles coalesce and the harmonic approximation fails. Approaches to overcoming this problem include a shallow-tunnelling correction to Wigner--Eyring TST\cite{zhang_shallow_2014} and uniform semiclassical instanton theories.\cite{upadhyayula_uniform_2023,pollak_multidimensional_2023,lawrence_semiclassical_2024,upadhyayula_corrections_2024} At lower temperatures, however, the steepest-descent approximation improves, as the fluctuations become closer to the instanton. In this regime,  $k_\text{inst}$  is typically closer to the exact quantum rate than $k^\text{SD}_\text{RP-TST}$. As a result,  $k^\text{SD}_\text{RP-TST}$ tends to underestimate the rate for a symmetric barrier and overestimate it for an asymmetric barrier. Numerical tests show that full (i.e.\ non-steepest-descent) RP-TST and RPMD rates obey the same trend.\cite{richardson_ring-polymer_2009,suleimanov_chemical_2016,mcintosh_quantum_2013,sun_well_2018}  

These findings suggest that it would be desirable to derive an `anharmonic instanton theory' combining the advantages of RP-TST, which includes anharmonic fluctuations around the instanton, with (standard) instanton theory, which benefits from the $\alpha$ factor, correctly describing the asymptotics of the deep-tunnelling regime. To our knowledge, however, a general nonperturbative anharmonic instanton theory has not yet been derived. A major difficulty is that rigorous derivations of instanton theory use semiclassical arguments that are equivalent to assuming the steepest-descent approximation from the outset, thus making it difficult to reinstate the neglected anharmonicity.\cite{richardson_derivation_2016} An alternative, heuristic, derivation of instanton theory is based on the `Im $F$' procedure, which starts from the partition function of the entire reactive system (which is of course unbounded), then makes it finite by rotating the instanton unstable mode in the complex plane.\cite{langer_statistical_1969,callan_fate_1977} It is intriguing that this trick works at all, since it can only be justified for metastable decay at absolute zero. A version of anharmonic instanton theory (free-energy instanton theory) has been obtained using `Im $F$',\cite{mills_generalized_1997} but does not yield a consistent improvement on RP-TST.\cite{zhang_which_2014}

There is, however, a rigorously derived version of anharmonic instanton theory which works for the special case of symmetric barriers. This is the `quantum instanton' approach,  derived by approximating the integral over time of the exact quantum flux autocorrelation function by steepest descent (while keeping the path-integrals fully anharmonic)\cite{miller_quantum_2003,yamamoto_efficient_2004,ceotto_quantum_2005,vanicek_quantum-instanton_2005,karandashev_accelerating_2015}. The reason this approach fails for asymmetrical barriers is that the dividing surfaces in the flux operators include Feynman paths that stray into the reactant or product regions, thus artificially lowering the free energy\cite{vaillant_semiclassical_2019}. This suggests that a derivation broadly along the lines of quantum instanton theory, using a more general concept of dividing surfaces, might yield a generally applicable version of anharmonic instanton theory. 

Here, we carry out such a derivation using Matsubara dynamics.  Matsubara dynamics is an approximation to the exact quantum dynamics which removes real-time coherences by smoothing the imaginary-time Feynman paths\cite{hele_boltzmann-conserving_2015,althorpe_path-integral_2021}. The smoothness makes the dynamics classical (in an extended path-integral phase space) yet quantum-Boltzmann conserving, without introducing artificial springs into the potential. Matsubara dynamics is numerically impractical owing to a serious phase problem, but is useful for analysis and deriving more practical methods. Here, we will use it to evaluate the initial decay rate of a flux auto-correlation function that uses instanton-adapted dividing surfaces in path-integral space. The resulting `Matsubara quantum instanton' (MQI) rate reduces to \(k_{\mathrm{inst}}\) in the steepest-descent limit and corrects the (non-steepest-descent) RP-TST rate with
\begin{equation}\label{al2}
k_\text{MQI} \approx \alpha k_\text{RP-TST},
\end{equation}
where $\alpha$ is the same as in \eqn{one}. We emphasise that this simple relation is not a heuristic fix, but the result of the Matsubara-dynamics derivation. The derivation also yields a direct link between traditional semiclassical derivations of instanton theory and path-integral methodology, and explains the origin and applicability of the `Im F' premise. Importantly, it combines the advantages of RP-TST and instanton theory, rigorously including anharmonic effects beyond earlier perturbative approaches \cite{dusek_perturbatively_2026} as well as correctly capturing the deep-tunnelling in the asymptotic limit.

Section~\ref{sec:2} gives the relevant path-integral background, including RP-TST, instantons, the use of smooth path-integrals and Matsubara dynamics. Section~\ref{sec:mqi} derives the MQI rate by introducing a pair of carefully constructed dividing surfaces, then applying steepest descent in time and in the instanton unstable mode (but not in the fluctuation modes).  Section~\ref{sec:analysis} analyses MQI and reports numerical results for one-dimensional barriers; Section~\ref{sec:multidimensional} generalises the theory to multiple dimensions and reports results for H + H$_2$ and H + CH$_4$. Section~\ref{sec:conclusions} concludes by suggesting possible generalizations of MQI.

\section{Background Theory}\label{sec:2}

For clarity, we will restrict the treatment in this Section and in Sec.~\ref{sec:mqi} to one-dimensional systems. However, the resulting theory generalises straightforwardly to multi-dimensions, as explained in Sec.~\ref{sec:multidimensional}.

\subsection{Exact quantum rate theory in  path-integral space}

Assuming quantum Boltzmann statistics, the exact quantum reaction rate can be calculated using\cite{miller_quantum_1983} \begin{align}\label{q1}
k{Z_r} &= \lim_{t\to\infty}C_{\mathrm{fs}}(t),
\end{align}
where $Z_r$ is the reactant partition function, and the flux--side time correlation function is
\begin{align}\label{quant}
C_{\mathrm{fs}}(t)
={}&\operatorname{Tr}\bigl[
e^{-\beta\hat H/2}\hat F
e^{-\beta\hat H/2}\nonumber\\
&\quad\times e^{i\hat Ht/\hbar}
\hat h e^{-i\hat Ht/\hbar}
\bigr],
\end{align}
where
\begin{align}
\hat F &= \frac{1}{2m}\left[
\delta(\hat q-q^\ddagger)\hat p
+\hat p\,\delta(\hat q-q^\ddagger)
\right],
\end{align}
and
\begin{align}
\hat h &= h(\hat q-q^\ddagger),
\end{align}
with $h(x)$ denoting a Heaviside function. The point $q=q^\ddagger$ can be any point along $q$ between the reactants and products, and generalises to a dividing surface in more than one dimension. In practice, the limit \(t\to\infty\) in \eqn{q1} need not be taken explicitly; it is sufficient for \(C_{\mathrm{fs}}(t)\) to reach a plateau.

Without approximation, we can represent $C_{\mathrm{fs}}(t)$ in imaginary-time path-integral space by splitting the quantum Boltzmann operator into $P$ imaginary timesteps ($e^{-\beta\hat H}\equiv[e^{-\beta\hat H/P}]^P$) and inserting identities, to obtain
\begin{align}\label{wiggy}
C_{\mathrm{fs}}(t)
={}&\int d\mathbf p\,d\mathbf q\,
W_P(\mathbf p,\mathbf q)\,\delta(q_1-q^\ddag){p_1\over m}
\nonumber\\
&\times e^{\mathcal L_Pt}
h(q_{P/2+1}),
\end{align}
with the generalised Wigner distribution
\begin{align}\label{eq:WP}
W_P(\mathbf p,\mathbf q)
={}&\frac{1}{(2\pi\hbar)^P}
\int d\boldsymbol\Delta
\prod_{j=1}^{P}
e^{ip_j\Delta_j/\hbar}
\nonumber\\
&\times
\left\langle q_{j-1}-\frac{\Delta_{j-1}}2
\right|e^{-\beta_P\hat H}
\left|q_j+\frac{\Delta_j}2\right\rangle.
\end{align}
By analogy with path-integral molecular dynamics (PIMD), we refer to the points ${\bf q}=(q_1,\dots,q_P)$ as `beads' with associated momenta ${\bf p}=(p_1,\dots,p_P)$. One can then picture the integrals over $({\bf p},{\bf q})$ as integrals over imaginary-time Feynman paths in a $2P$-dimensional phase space. The operator \(\mathcal L_P\) is the exact quantum Liouvillian, obtained by Wigner-transforming the sum of the \(P\) beadwise Hamiltonian commutators.\cite{hele_boltzmann-conserving_2015} We emphasise that \eqn{wiggy} is exact, as integration over $({\bf p},{\bf q},{\bm \Delta})$ collapses the identities and regenerates \eqn{quant}.

\subsection{Matsubara dynamics approximation}\label{sec:matsubara}

We can obtain the Matsubara dynamics approximation to \eqn{wiggy} by Fourier-smoothing the imaginary-time paths in $({\bf p},{\bf q})$. We define a set of $M$ orthogonal `normal mode' coordinates\footnote{So-called because these coordinates diagonalise the harmonic spring terms in the ring-polymer Hamiltonian.}
\begin{equation}
\begin{aligned}
Q_n &= \lim_{P \to \infty} \sqrt{\frac{1}{P}}
    \sum_{l=1}^{P} T_{ln} \, q_l, \\
&\quad n = 0, \pm 1, \ldots, \pm\overline{M},
\end{aligned}
\end{equation}
where $M$ is odd and $\overline{M}=(M-1)/2$, with
\begin{equation}
 T_{ln} =
\begin{cases}
 P^{-1/2}, & n = 0, \\
 \sqrt{\frac{2}{P}}\sin\!\left(\frac{2\pi l n}{P}\right),
    & \substack{n=1,\ldots,\overline{M}},\\
 \sqrt{\frac{2}{P}}\cos\!\left(\frac{2\pi l n}{P}\right),
    & \substack{n=-1,\ldots,-\overline{M}}
\end{cases}.
\end{equation}
We can then smooth the original jagged Feynman paths by setting $M\ll P$ which converts each `jagged' sequence of points $(q_1,q_2,\dots,q_P)$ into a smooth and differentiable function
 \begin{equation}\label{eq:qoftau}
\begin{aligned}
q(\tau) = Q_0 + \sqrt{2}\sum_{n=1}^{\overline{M}}\bigl[&Q_n\sin(\omega_n\tau)\\
  &+Q_{-n}\cos(\omega_n\tau)\bigr]
\end{aligned}
\end{equation}
of imaginary time $\tau\in[0,\beta\hbar]$. The `Matsubara frequencies' 
\begin{equation}
\omega_n = \frac{2\pi n}{\beta\hbar}
\end{equation}
ensure that $q(\tau+\beta\hbar) = q(\tau)$. Smoothing ${\bf p}$ in an analogous way, and smoothing the quantum Liouvillian (by projecting out coupling to `jagged' normal modes with $|n|>\overline M$), we obtain
\begin{align}
k{Z_r}\simeq k_\mathrm{mat}{Z_r} &= \lim_{t\to\infty}\lim_{M\to\infty}C_{\mathrm{fs}}^{[M]}(t),
\end{align}
where
\begin{align}\label{matsfs}
C_{\mathrm{fs}}^{[M]}(t)
={}&\int d\mathbf P\,d\mathbf Q\,
W_M(\mathbf P,\mathbf Q)\,\delta(f_-) \dot f_{-}h(f_{\mathrm{+},t})
\end{align}
is the Matsubara dynamics approximation to $C_\mathrm{fs}(t)$ of \eqn{quant}. The smoothing has converted the quantum Boltzmann distribution into
\begin{equation}
W_M(\mathbf P,\mathbf Q)
=\frac{\mathcal N_M}{(2\pi\hbar)^M}
e^{-\beta[H_M+i\theta_M]},
\end{equation}
where
\begin{align}
H_M(\mathbf{P}, \mathbf{Q}) &= \frac{\mathbf{P}^2}{2m} + U_M(\mathbf{Q})
\end{align}
is the Matsubara Hamiltonian,
with 
\begin{align}
U_M(\mathbf{Q})={1\over \beta\hbar}\int_0^{\beta\hbar}\!d\tau\,V[q(\tau)],
\end{align}
and
\begin{align}
\theta_M(\mathbf P,\mathbf Q)
&=-\sum_{n=-\overline M}^{\overline M}\omega_n P_nQ_{-n}.
\end{align}
Despite the difference in form between $W_M$ and $W_P$ of \eqn{eq:WP}, both these expressions give the exact quantum Boltzmann distribution in the limits $M\to\infty$ and $P\to\infty$, respectively. This is because the normalisation factor $\mathcal N_M=(2\pi)^{M-1}(\overline M!)^2$ accounts for the non-smooth modes $|n|>\overline M$ excluded from the integral of \eqn{matsfs}. However, the smoothing does not recover the exact quantum dynamics in the limit $M\to\infty$. Instead, it approximates the dynamics by that of an ensemble of  classical trajectories generated by $H_M(\mathbf P,\mathbf Q)$ in the extended $2M$-dimensional phase space $({\bf P},{\bf Q})$---this is Matsubara dynamics.
The dividing surfaces, chosen to be separated by half the imaginary-time period, are given by
\begin{align}\label{fpm}
f_-({\bf Q}) &= q(0)-q^\ddag\nonumber\\
f_+({\bf Q}) &= q(\beta\hbar/2)-q^\ddag,
\end{align}
and the $t$-subscript in \eqn{matsfs} (and elsewhere below) indicates that $f_{+,t}$ is evaluated along a Matsubara dynamics trajectory at time $t$.

We emphasise that the only approximation made in obtaining \eqn{matsfs} is the smoothing of the imaginary-time paths and the quantum Liouvillian. The smoothing alone has caused the real-time forward and backward Feynman paths in the exact quantum propagator to linearise, thus resulting in classical trajectories in the space \(({\bf P},{\bf Q})\). This linearisation is also made (without smoothing) in the linearised semiclassical initial-value representation (LSC-IVR) method,\cite{wang_semiclassical_1998} and, like LSC-IVR, Matsubara dynamics is exact in the limit $t\to 0$ provided the function to be propagated involves no terms cubic or higher in the momenta. However, a major advantage of producing the linearisation by smoothing is that, unlike LSC-IVR, Matsubara dynamics conserves the quantum Boltzmann distribution, because the classical trajectories conserve the Matsubara phase \(\theta_M\). We now derive this result, since \(\theta_M\) will play a central role in the derivation of Sec.~\ref{sec:mqi}.

\subsection{Symmetries of the Matsubara phase}\label{sec:phase-symmetry}
Consider translating the origin of imaginary time by an amount $\tau_0$
\begin{align}
\tau \to \tau + \tau_0,
\end{align}
under which each loop $(q(\tau),p(\tau))$ moves along its own contour, like a snake chasing its own tail, without changing its shape. It is easy to show that both $H_M$ and $\theta_M$, and thus $W_M$, are symmetric under such $\tau$-translation. To see how individual paths transform, consider
\begin{align}
q(\tau + \tau_0) = q(\tau) + \tau_0{\partial q(\tau)\over\partial \tau} +\mathcal{O}(\tau_0^2).
\end{align}
The function $\partial q(\tau)/\partial \tau$ is the {\em tangent vector}, namely the set of directions in which the continuum of points in $q(\tau)$ move under an infinitesimal $\tau$-translation. Differentiating \eqn{eq:qoftau}, we see that $\partial q(\tau)/\partial \tau$ can be represented in normal-mode space by the vector
\begin{align}
t_n = -\omega_n Q_{-n},
\end{align}
with square norm
\begin{align}
{\mathcal S}_M({\bf Q}) = \lVert\mathbf t\rVert^2 =\sum_{n=-\overline M}^{\overline M} \omega_n^2 Q_n^2.
\end{align}
Thus the phase can be written
\begin{align}
\theta_M({\bf P},{\bf Q}) =  \sum_{n=-\overline M}^{\overline M} t_n P_n
\end{align}
and is therefore the momentum conjugate to $\tau_0$, which explains why it is conserved.

Another useful property of $\theta_M$ is that it changes sign under a reversal of imaginary time.
\begin{align}
\tau \to \beta\hbar - \tau.
\end{align}
This property ensures that integrals such as \eqn{matsfs} are real.

\subsection{Transition-state theory in Matsubara space}\label{sec:mats-tst}

The sole effect of the smoothing approximation in Matsubara dynamics is to remove real-time coherences. We would thus expect $k_{\mathrm{mat}}$ to give an excellent approximation to the exact quantum rate $k$, since the effects of quantum interference typically do not survive the averaging in a thermal reaction rate. Unfortunately, the phase $\theta_M$ is highly oscillatory, which makes real-time propagation within Matsubara dynamics and the numerical evaluation of \eqn{matsfs} highly impractical.

However, we can exploit some of the similarities of \eqn{matsfs} with its classical counterpart and consider its $t\to 0_+$ limit. In classical rate theory, the $t\to 0_+$ limit gives the transition-state theory (TST) rate, which is a good approximation to the exact (classical) rate provided recrossing through the dividing surface is small. Such a dividing surface is easy to construct for a large number of `direct' gas-phase or gas-surface reactions, for which it can be chosen to be the hyperplane orthogonal to the unstable mode at the potential energy saddle point.
One can apply an analogous TST approximation within Matsubara dynamics. We need to shift and rotate the dividing surfaces in \eqn{matsfs} such that
\begin{align}\label{fcom}
f_-({\bf Q}) = f_+({\bf Q}) = f({\bf Q}).
\end{align}
As in classical TST, the precise form and location of $f$ depend on the nature of the saddle point. However, we know a priori that $f({\bf Q})$ must have $\tau$-translation symmetry, for two reasons. First, $A_M$ is invariant to $\tau$-translation so there is no reason for the optimal dividing surface to distinguish between paths that differ only in their choice of imaginary-time origin. Second,  it was shown in ref.~\onlinecite{hele_derivation_2013} that a smooth, $\tau$-symmetric, $f({\bf Q})$ is necessary to give a positive TST rate.

Substituting \eqn{fcom} into \eqn{matsfs} and taking the $t\to 0_+$ limit such that
\begin{align}
\lim_{t\to0^+}h[f({\bf Q}_t)] = h[\dot f({\bf Q},{\bf P})]
\end{align}
we obtain
\begin{align}
k_\text{mat-TST}{Z_r} =&\lim_{M\to\infty}\int d\mathbf P\,d\mathbf Q\,
W_M(\mathbf P,\mathbf Q)\nonumber\\&\times\delta[f({\bf Q})] \dot f(\mathbf P,\mathbf Q)h[\dot f(\mathbf P,\mathbf Q)],
\end{align}
from which we can eliminate the phase by analytically continuing
\begin{align}\label{ancon}
P_n \to P_n + im\omega_nQ_{-n}
\end{align}
to give\footnote{Note that the $\tau$-translation symmetry of $f$ ensures that the analytic continuation of ${\bf P}$ leaves $\dot f$ unchanged.}
\begin{align}\label{matst}
k_{\text{mat-TST}}Z_r
={}&\lim_{M\to\infty}\frac{{\mathcal N}_M}{(2\pi\hbar)^M}
\int d\mathbf P\,d\mathbf Q\nonumber\\
&\times e^{-\beta [H_M(\mathbf P,\mathbf Q)+m{\mathcal S}_M({\bf Q})/2]}
\delta[f(\mathbf Q)] \nonumber\\
&\times\dot f(\mathbf P,\mathbf Q)
h[\dot f(\mathbf P,\mathbf Q)].
\end{align}
Because $k_{\text{mat-TST}}$ is a static property we can evaluate it equivalently in the space of the non-smooth ${\bf p}$ and ${\bf q}$ paths, as
\begin{align}
k_{\text{mat-TST}}Z_r
={}&\lim_{P\to\infty}{1\over(2\pi\hbar)^P}
\int d\mathbf p\,d\mathbf q\nonumber\\
&\times e^{-\beta [H_P(\mathbf p,\mathbf q)+m{\mathcal S}_P({\bf q})/2]}
\delta[f(\mathbf q)] \nonumber\\
&\times\dot f(\mathbf p,\mathbf q)
h[\dot f(\mathbf p,\mathbf q)],
\end{align}
where $H_P$ and $\mathcal S_P$ are the non-smooth `ring-polymer' counterparts of $H_M$ and $\mathcal S_M$. In this form, $k_{\text{mat-TST}}$ was discovered heuristically long before Matsubara dynamics and is referred to as centroid-TST in the case that $f=Q_0$,\cite{gillanQuantumSimulation1987,gillan_quantum-classical_1987,voth_rigorous_1989} and ring-polymer molecular dynamics TST (or RP-TST) in the case of a general $\tau$-symmetric $f$.\cite{richardson_ring-polymer_2009,hele_derivation_2013} Thus
\begin{align}
k_{\text{mat-TST}} \equiv k_{\text{RP-TST}}.
\end{align}
Because the Matsubara dynamics of $f$ is exact in the limit $t\to 0$, $k_{\text{mat-TST}}$ can also be regarded as a quantum transition-state theory, since it describes the exact quantum flux through $f$ in the limit $t\to 0_+$. For clarity and consistency with the literature, we will refer to this rate in what follows as the RP-TST rate and denote it by $k_{\text{RP-TST}}$.

\subsection{Instantons}

For a direct gas-phase or gas-surface reaction, the optimal TST dividing surface is often well approximated by the unstable mode of the potential energy saddle point. In RP-TST, this generalises to a $\tau$-symmetric $f$, orthogonal to the unstable mode of the saddle point of the path-integral action\footnote{Strictly speaking, $A_M$ is the path-integral action per unit $\beta\hbar$.}
\begin{align}
A_M({\bf Q}) =  U_M({\bf Q}) + {m\over 2}{\mathcal S}_M({\bf Q}).
\end{align}
The form of this saddle changes as $\beta$ passes through the crossover (inverse) temperature
\begin{align}
\beta_c = {2\pi\over\hbar|\omega|},
\end{align}
where $\omega$ is the classical barrier frequency. For $\beta<\beta_c$, the saddle collapses to a point $q(\tau)=Q_0$ located at the barrier top, which corresponds to the shallow-tunnelling regime described by Wigner's correction factor. In the `deep-tunnelling' regime below the crossover temperature ($\beta>\beta_c$), the saddle becomes a delocalised `instanton' path, which resembles an unstable periodic orbit on $-V$, with period $\beta\hbar$ (see Fig.~\ref{fig:instorbit}).\cite{richardson_ring-polymer_2009}

The $\tau$-translation symmetry of $A_M$ ensures that there is in fact a continuous `smear' of such orbits. We can pick one of the orbits  as a reference orbit $q^\mathrm{inst}(\tau)$ at $\tau_0=0$. The `smear' of orbits is then given by $q^\mathrm{inst}(\tau+\tau_0)$. In normal-mode space, with the reference geometry written as ${\bf Q}^\mathrm{inst}(0)$, the instanton `smear' is generated by
\begin{equation}
\begin{aligned}\label{smear}
Q^{\mathrm{inst}}_n(\tau_0) &=
Q^{\mathrm{inst}}_n(0)\cos\omega_n\tau_0\\
&\quad-Q^{\mathrm{inst}}_{-n}(0)\sin\omega_n\tau_0,
\end{aligned}
\end{equation}
with $\tau_0\in[0,\beta\hbar]$.
The RP-TST dividing surface $f$ therefore needs to pass simultaneously through ${\bf Q}^\mathrm{inst}(\tau_0)$ at each value of $\tau_0$, and to be orthogonal to each of the unstable Hessian modes. Because $f$ is independent of $\tau_0$, these conditions can in principle be met, although writing out such an $f$ in Cartesian coordinates is difficult. For a symmetric or nearly symmetric barrier, or for any barrier just below crossover, the unstable mode is dominated by the centroid, and in such cases $f=Q_0$ gives a very good approximation to the optimal dividing surfaces. However, away from these limits, $f$ resembles a hypercone swept out as $\tau_0$ varies from 0 to $\beta\hbar$. Fortunately, one can obtain $f$ easily using curvilinear coordinates, as set out in Sec.~\ref{sec:curvilinear} below.

\subsection{Steepest-descent RP-TST and instanton theory}
 
One can, however, evaluate \eqn{matst} by steepest descent without using curvilinear coordinates by applying the Faddeev--Popov trick.\cite{faddeev_feynman_1967} This exploits the $\tau_0$-independence of the integrand, such that an insertion of $\beta\hbar \delta(\tau_0)$  leaves the integral unchanged. We expand $A_M$ around the reference geometry ${\bf Q}^\mathrm{inst}$ as
\begin{align}\label{ax}
A_M({\bf Q}) &= A_M^\mathrm{inst}-{m\over 2}|\eta_{-1}|^2 X_{-1}^2 +{m\over 2}
  \sum_{l=1}^{M-2} \eta_l^2 X_l^2      \nonumber\\&+  \mathcal{O}\left({\bf {X}}^2 \right),
\end{align}
where ${\bf X}$ are the normalised  hessian normal modes
 \begin{align}\label{hesc}
X_l = \sum_{n=-\overline M}^{\overline M} C_n^{(l)}(Q_n-Q^\mathrm{inst}_n),\quad l= -1,\dots,M-2,
\end{align}
and $\eta_l$ the associated frequencies, with $X_{-1}$ defined to be the unstable eigenmode and ${\bf X}'\equiv X_l,l=1,\ldots,M-2$ the stable modes describing the quantum thermal fluctuations around the instanton. The remaining mode $X_0$ does not appear in \eqn{ax} since it has zero frequency and is constrained by the $\delta(\tau_0)$, as it points along the instanton tangent vector, i.e.,
 \begin{align}
 X_0 = {1\over \sqrt{S_0}} \sum_n t_n^\mathrm{inst} Q_n,
 \end{align}
 with 
  \begin{align}
 t_n^\mathrm{inst} &= -\omega_n Q_n^\mathrm{inst}\\
S_0 &= \lVert\mathbf t^\mathrm{inst}\rVert^2 = \sum_n\omega_n^2 \left[Q^\mathrm{inst}_n\right]^2.
\end{align} 
To treat the $\delta(\tau_0)$, we note that a
 small displacement $d\tau_0$ around the instanton has length
  \begin{align}
 ds = \lVert\mathbf t^\mathrm{inst}\rVert d\tau_0,
 \end{align} 
 and hence 
  \begin{align}
  dX_0 = \sqrt{S_0} d\tau_0.
   \end{align}
 Inserting the $\beta\hbar\delta(\tau_0)$ into \eqn{matst}, approximating $A_M$ by \eqn{ax} and evaluating the Gaussian integrals, we thus obtain \begin{align}
k_{\text{RP-TST}}^{\mathrm{SD}}Z_{\mathrm r}
={}&\lim_{M\to\infty}
\frac{\mathcal N_M}{2\pi\hbar}
\sqrt{\frac{mS_0}{2\pi\beta}}
\nonumber\\
&\times e^{-\beta A_M^{\mathrm{inst}}}
\prod_{l=1}^{M-2}
\frac{1}{\beta\hbar\eta_l},
\end{align} which is the familiar steepest-descent approximation to RP-TST.

 As mentioned in the Introduction, the instanton theory
  rate $k_\text{inst}$ is derived by another route, but is closely related to 
$k^\text{SD}_\text{RP-TST}$  by
 \begin{equation}
k_\text{inst} = \alpha k^\text{SD}_\text{RP-TST};\quad\quad \alpha = {\omega_1\over |\eta_{-1}|}.
\end{equation}
We defer a discussion of how to derive $k_{\mathrm{inst}}$ to Sec.~\ref{sec:emergence}.

\section{Derivation of MQI theory}\label{sec:mqi}

Here we present the main result of this paper: the derivation, using Matsubara dynamics, of an anharmonic version of instanton theory, which we call Matsubara quantum instanton (MQI) theory. The derivation proceeds as follows. Sec.~\ref{sec:curvilinear} introduces an instanton-based coordinate system in which $\tau_0$ is treated explicitly as a curvilinear coordinate; Sec.~\ref{sec:limitations} discusses the need for $\tau_0$-dependent dividing surfaces, motivating Sec.~\ref{sec:qi-framework}, which explains how to express the Matsubara rate as a steepest-descent integral in time;  Secs.~\ref{sec:flux-expansion} and \ref{sec:integral} evaluate the integrals to obtain the MQI rate.

\subsection{Curvilinear instanton coordinates}\label{sec:curvilinear}

By analogy with Miller--Handy--Adams reaction coordinates,\cite{miller_reaction_path_1980} we  define a set of curvilinear instanton coordinates $(\tau_0,\boldsymbol\xi)$, which locate each point ${\bf Q}$ with respect to the nearest instanton geometry $Q^{\mathrm{inst}}_n(\tau_0)$ using
\begin{align}\label{curvi}
Q_n =  Q^{\mathrm{inst}}_n(\tau_0)
+ \sum_{l\ne 0}
c_n^{(l)}(\tau_0)\xi_l.
\end{align}
The instanton reference geometry ${\bf Q}^{\mathrm{inst}}(\tau_0)$ depends on $\tau_0$ as in \eqn{smear}, and the coefficients $c_n^{(l)}(\tau_0)$ transform in the same way with respect to the reference coefficients $c_n^{(l)}(0)$, which are defined to equal the normalised Hessian eigenvector coefficients $C_n^{(l)}$ of \eqn{hesc}.
This ensures that the ${\bm \xi}$ coordinates have $\tau$-translation symmetry, and that each $\xi_l$ points in the same direction as the corresponding Hessian eigenvector at each geometry ${\bf Q}^{\mathrm{inst}}(\tau_0)$ around the instanton `smear'. The $C_n^{(0)}$ eigenmode is omitted from the sum since it points along the instanton tangent vector ${\bf t}^{\mathrm{inst}}$, and this degree of freedom is now described by $\tau_0$. The orthogonality of the $C_n^{(0)}$ ensures that the $c_n^{(l)}(\tau_0)$ are mutually orthogonal at every value of $\tau_0$ and also that
\begin{equation}\label{tortho}
 \sum_{n=-\overline M}^{\overline M} t_n^\mathrm{inst}(\tau_0) c_n^{l}(\tau_0) =0, \quad l\ne 0.
\end{equation}

The integration measure in these coordinates is
\begin{equation}\label{meas}
 \int_0^{\beta\hbar} d\tau_0\int_{J>0} d{\bm\xi} J({\bm \xi})\ldots = \int d{\bf Q}\ldots,
\end{equation}
where the $J>0$ condition is necessary to avoid double-counting the fluctuations around the instanton.\footnote{This condition is analogous to requiring that $r>0$ when transforming from Cartesian to polar coordinates.} The (absolute value of) $J$ gives the element of length associated with an infinitesimal $\tau$-translation of a path, and is given by
\begin{equation}
J({\bm \xi}) = {S({\bm \xi})\over \sqrt{S_0}},
\end{equation}
with
\begin{align}\label{Sdef}
S({\bm \xi}) &= {\mathbf t}^\mathrm{inst}(\widetilde\tau_0)\cdot\mathbf t
= \sum_n \omega_n^2
Q_n^\mathrm{inst}(\widetilde\tau_0)Q_n,
\end{align}
where $\widetilde\tau_0$ is the value of $\tau_0$ needed to rotate the instanton geometry to the position closest to ${\bf Q}$, thus ensuring that $S({\bm \xi})$ has $\tau$-translation symmetry.

It is now easy to identify the RP-TST reaction coordinate $f$ of Sec.~\ref{sec:mats-tst} as
\begin{align}f({\bf Q})=\xi_{-1},\end{align}
since by construction $\xi_{-1}$ simultaneously describes the displacement along all the unstable modes around the instanton `smear' ${\bf Q}^{\mathrm{inst}}(\tau_0)$. Differentiating \eqn{curvi} with respect to time and inverting to obtain $\partial\xi_{-1}/\partial Q_n$, we obtain
\begin{align}\label{xidot}
\dot\xi_{-1}
&=\frac{1}{m}\sum_n
\left[
c_n^{(-1)}-\frac{B_{-1}({\bm \xi})}{S}t_n^\mathrm{inst}
\right]P_n,
\end{align}
where
\begin{align}\label{bdef}
B_{-1}({\bm \xi})&=\mathbf c^{(-1)}\cdot\mathbf t.
\end{align}
The quantity $B_{-1}$ is $\tau_0$-independent and equal to zero at the instanton, owing to \eqn{tortho}. In general, $B_{-1}$ is non-zero because the tangent vector $\mathbf t$ of a given Feynman path is not necessarily orthogonal to  $\xi_{-1}$  unless the path has the same shape as the instanton. However, we expect $B_{-1}$ is likely to remain small, since $B_{-1}$ is also zero for $f=Q_0$, indicating that $B_{-1}$ is most likely to become appreciable for strongly asymmetric barriers at low temperatures, in which case the Feynman paths have roughly the same shape as the instanton (for which $B_{-1}$=0). 

\subsection{Limitations of a $\tau_0$-invariant dividing surface}\label{sec:limitations}

We now have a general prescription for choosing a dividing surface $f$ which is likely to be close to the optimal RP-TST dividing surfaces for many gas-phase and gas-surface reactions, and which is necessarily $\tau_0$-independent. However, it has been known from ref.~\onlinecite{althorpe_derivation_2013} that such surfaces do not perfectly capture the flux from reactants to products, as one cannot prove that their inclusion in an exact quantum calculation would yield the exact rate as $t\to\infty$.
 The authors of ref.~\onlinecite{althorpe_derivation_2013} investigated this problem, but because this work was written before the derivation of Matsubara dynamics, they were only able to deduce that the exact quantum rate is affected by recrossing orthogonal to $f$. Difficulties with centroid-based quantum TST for asymmetric and metastable potentials had also been investigated earlier.\cite{jangModificationPath1999} 

\begin{figure}
    \centering
    \includegraphics[width=\linewidth]{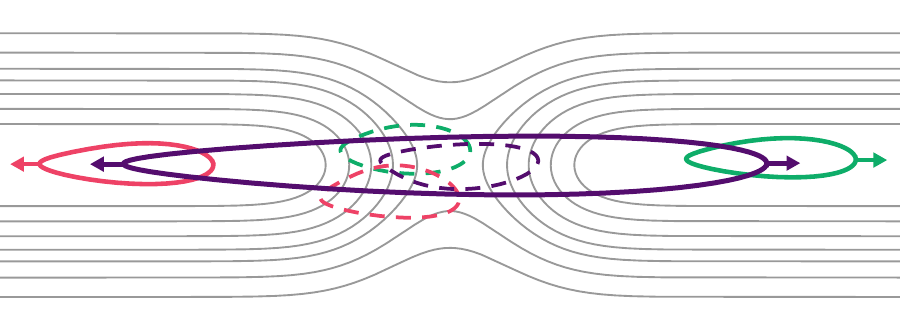}
    \caption{Schematic picture of different types of Matsubara loops at $t=0$ (dashed) and after a sufficiently long time that the flux-side time-correlation function has developed a plateau (solid). }
    \label{fig:paths}
\end{figure}

Within the Matsubara dynamics approximation, however, it is easy to see why a $\tau_0$-independent $f$ cannot yield the exact Matsubara rate. Fig.~\ref{fig:paths} shows examples of Matsubara loops at $t=0$, when they are constrained by the dividing surfaces to the vicinity of the barrier, and at a later time when $C_{\mathrm{fs}}(t)$ of \eqn{matsfs} (which yields the exact Matsubara rate) has plateaued. The dividing surface $f_+$ inside the Heaviside function in \eqn{matsfs} records whether the point $q(\beta\hbar/2)$ on a given path has finished on the product side of the barrier. Because $W_M$ is independent of $\tau_0$, we can average over all the paths related by $\tau$-translation, replacing $h[q(\beta\hbar/2,t)]$ by
\begin{align}
 w[q] &={1\over\beta\hbar} \int_0^{\beta\hbar}\!d\tau h[q(\tau)].
\end{align}
This quantity measures the fraction of each Matsubara loop that finishes on the product side of the barrier at large times. At high temperatures, most of the paths that survive averaging over $\theta_M$ will be compact and thus resemble either the green (reacted) or pink (non-reacted) paths in Fig.~\ref{fig:paths}, finishing entirely on one side of the barrier or the other. For such paths, $w$ is either 1 (reacted) or 0 (non-reacted). However, at low temperatures, paths resembling the purple path will become more common. These split over the barrier, giving fractional values of $w\in[0,1]$. In using a $\tau_0$-independent dividing surface such as $f=\xi_{-1}$, one is therefore coarse-graining $w$ such that it is either 0 or 1. For example, if $f=Q_0$, $w=1$  if the centroid (i.e.~the centre of mass of the entire loop) finishes on the product side, or 0 otherwise.

To improve on RP-TST, we thus need to use a dividing surface which depends on $\tau_0$ and is capable of yielding better estimates of $w$. However, we cannot base a TST approximation to the flux-side correlation function on such a surface since we know that the optimal dividing surface must be $\tau_0$-independent (see above).  This motivates us to turn to the quantum instanton derivation of Ref.~\onlinecite{miller_quantum_2003}, which is based on the flux autocorrelation function, which involves two different delta-function constraints. As we shall see, this allows us to employ two different $\tau_0$-dependent dividing surfaces which collectively constrain $\xi_{-1}=0$.

\subsection{Quantum instanton framework and dividing surfaces}\label{sec:qi-framework}

The quantum instanton rate is obtained by making a steepest-descent approximation to the integral over time in the exact quantum rate expression\cite{miller_quantum_2003,ceotto_quantum_2005}
\begin{align}\label{qff}
k{Z_r} &=  \int_0^\infty
C_{\mathrm{ff}}(t)\,\mathrm{d}t,
\end{align}
where
\begin{align}
C_{\mathrm{ff}}(t)
={}&\operatorname{Tr}\bigl[
e^{-\beta\hat H/2}\hat F
e^{-\beta\hat H/2}\nonumber\\
&\quad\times e^{i\hat Ht/\hbar}
\hat F e^{-i\hat Ht/\hbar}
\bigr].
\end{align}
The Matsubara approximation to \eqn{qff} is obtained by taking the time derivative of $C_{\mathrm{fs}}^{[M]}(t)$, to give
\begin{align}\label{matsff}
C_{\mathrm{ff}}^{[M]}(t)
={}&\int d\mathbf P\,d\mathbf Q\,
W_M(\mathbf P,\mathbf Q)\,F_-(-t/2)F_+(t/2),
\end{align}
where we have used detailed balance to split the time evolution over the   flux functions
\begin{align}
F_\pm(t) = \delta(f_{\pm,t}) \dot f_{\pm,t}.
\end{align}

As derived, the dividing surfaces $f_\pm$ are as given by \eqn{fpm} of Sec.~\ref{sec:matsubara}. Using these particular dividing surfaces, we could take the log derivatives of $C_{\mathrm{ff}}^{[M]}(t)$ at $t=0$, then evaluate the integral over $t$ by steepest descent. However, such a derivation would just give back quantum instanton theory (since the Matsubara dynamics of $f_\pm$ is exact in the limit $t\to 0$), which fails for asymmetrical barriers by not correctly including the fluctuations around the instanton.\cite{vaillant_semiclassical_2019} We therefore construct more general dividing surfaces in path-integral space, seeking a  pair of $f_\pm$ which
\begin{enumerate}
\renewcommand{\labelenumi}{(\alph{enumi})}
\item constrain $\xi_{-1}=0$ at $t=0$,  but do not interfere with the quantum thermal fluctuations around the instanton described by $\xi_l$, $l=1,\ldots,M-2$;
\item are orthogonal like those of \eqn{fpm}, since this is likely to maximise the rate of decay of $C_{\mathrm{ff}}^{[M]}(t)$ and thus improve the accuracy of the steepest-descent approximation in $t$;
\item correctly yield the $\tau_0$-averaged flux $\dot w[q]$.
\end{enumerate}
The surfaces 
\begin{align}\label{fpmap}
f_\pm(\tau_0,{\bm \xi}) = \xi_{-1} \pm y(\tau_0,{\bm \xi})
\end{align}
with
\begin{align}
y(\tau_0,{\bm \xi}) = {K({\bm \xi})\over \omega_1}\cos \omega_1 \tau_0,
\end{align}
and
\begin{align}\label{kjb}
K({\bm \xi}) = \sqrt{J^2({\bm \xi})+B_{-1}^2({\bm \xi})}\simeq J({\bm \xi})
\end{align}
satisfy (a) and (b) (where the latter can be shown using the derivatives ${\partial {\bm \xi}/\partial {\bf Q}}$); they also satisfy (c) to within the accuracy of the steepest-descent-in-time approximation, as we will show below.

\subsection{Expanding the flux functions}\label{sec:flux-expansion}

To implement the steepest-descent in time, one needs to expand all terms to third order in $t$, then keep only those terms that contribute to the quadratic time-dependence of the exponent. This is a lengthy derivation, so for clarity we will include here only those terms in $t$ that survive this procedure, which will result in our writing some mixed-order expansions. 

Using the above convention, we expand $F_\pm(\pm t/2)$ as
\begin{align}
F_\pm(\pm t/2)&= \delta\left[\xi_{-1}\pm (y\pm\dot y t)\right](\dot \xi_{-1}\pm \dot y) + \dots.
\end{align}
The product of the two flux operators in \eqn{matsff} can then be written\footnote{We have used $\delta(x+y)\delta(x-y) = \frac{1}{2} \delta(x)\delta(y)$.}
\begin{align}\label{fp1}
{\omega_1\over 2K} \delta\left(\xi_{-1} +  {\dot yt\over2}\right) \delta\left(\cos\omega_1\tau_0 \right) ( {\dot\xi_{-1}}^2 - {\dot y}^2)  +\dots.
\end{align}
The two solutions to the second constraint ($\tau_0=\frac{\beta\hbar}{4},\frac{3\beta\hbar}{4}$) are interchangeable under imaginary-time reversal and thus contribute equal real parts and opposite imaginary parts to the integral (see Sec.~\ref{sec:phase-symmetry}). We may thus rewrite 
\begin{align}
{\omega_1\over 2} \delta(\cos\omega_1\tau_0) = \delta\left(\tau_0 -{\beta\hbar\over 4}\right)
\end{align}
provided we discard any imaginary parts that arise in the integrand.

The time derivative $\dot\xi_{-1}$ is given in \eqn{xidot}. To evaluate $\dot y$ we note that 
\begin{align}
\dot \tau_0 = {1\over m}\sum_{n=-\overline M}^{\overline M} {\partial \tau_0\over \partial Q_n} P_n.
\end{align}
Differentiating \eqn{curvi} with respect to $t$ and inverting the resulting matrix equation we find that
${\partial \tau_0/ \partial {\bf Q}} = {{\bf t}^\mathrm{inst}/ S}$ (see Fig.~\ref{fig:instfig}), so that
\begin{align}
\dot \tau_0 = {L\over m J},
\end{align}
where
\begin{align}\label{ldef}
L = {1\over \sqrt{S_0}}\sum_{n=-\overline M}^{\overline M} t_n^\mathrm{inst}( \tau_0)P_n.
\end{align}
In other words, $L$ is now a (normalised) linear momentum pointing along the tangent vector at $\tau_0=\beta\hbar/4$ (which is the value of $\tau_0$ at which ${\bf Q}^{\mathrm{inst}}(\tau_0)$ should be evaluated in \eqn{ldef}). We thus obtain
\begin{align}
\dot y\left( \frac{\beta\hbar}{4},{\bm \xi}\right) = {LK({\bm \xi}')\over mJ({\bm \xi})}.
\end{align}

Collecting the above, we can now rewrite the product of flux operators in \eqn{matsff} as
\begin{align}\label{ffex}
{1\over K} \delta\left(\xi_{-1} +  {LKt\over2Jm}\right) \delta\left(\tau_0 -{\beta\hbar\over 4}\right) \left( {\dot\xi_{-1}}^2 - {L^2K^2\over m^2J^2}\right)  +\dots.
\end{align}

\subsection{Evaluating the integral and obtaining the MQI rate}\label{sec:integral}

Using these expressions for the flux functions, we can now carry out the steepest-descent integral over time and also integrate out the momenta to obtain the MQI rate. To simplify the algebra, we make two additional steepest-descent approximations in $\xi_{-1}$ and $L$.
The first of these allows us to approximate $A_M$ as
\begin{align}\label{amxi}
A_M(\boldsymbol\xi)
={}&A_M(\boldsymbol\xi')
-\frac{m|\eta_{-1}|^2}{2}\xi_{-1}^2
+O\!\left(|\xi_{-1}|
\|\boldsymbol\xi\|^2\right),
\end{align}
where $\boldsymbol\xi'\equiv(\xi_1,\dots,\xi_{M-2})$, $A_M(\boldsymbol\xi')\equiv A_M(0,\boldsymbol\xi')$ (and likewise below for other functions of ${\bm \xi}$). This approximation neglects anharmonic coupling between $\xi_{-1}$ and the fluctuation modes away from the saddle; it  is non-essential but simplifies the algebra. The steepest descent approximation in $L$ has the same range of validity as the steepest descent in $t$, as we discuss in Sec.~\ref{sec:validity} below.

With $A_M$ expanded as above, we convert \eqn{matsff} to curvilinear coordinates using \eqn{meas}, expand   the flux functions using \eqn{ffex} and integrate out the delta functions, to obtain
\begin{align}
C_{\mathrm{ff}}^{[M]}(t)
={}&\frac{\mathcal N_M}{(2\pi\hbar)^M}\int\!d{\bf P}
\int_{J>0}d\boldsymbol\xi'{J\over K}\,e^{-\beta\mathbf P^2/2m}\nonumber\\
&\times e^{|\eta_{-1}|^2L^2K^2t^2\beta/8J^2m}e^{-\beta A_M(\boldsymbol\xi')}\nonumber\\
&\times e^{\beta (m\mathcal S_M/2-i\theta_M)}\nonumber\\
&\times \left({\dot\xi_{-1}}^2 - {K^2L^2\over J^2m^2}\right) + \dots,
\end{align}
where the dots indicate that we have left out the higher powers of $\xi_{-1}$ and $t$ consistent with the steepest-descent approximations in these variables.
We then analytically continue ${\bf P}$ as in \eqn{ancon}, which converts the third line in the above to unity, and transforms
\begin{align}\label{ltoj}
L \to L + imJ,
\end{align}
giving\footnote{Strictly, the analytic continuation of the momentum depends on \(\xi_{-1}\), whose value is fixed by the delta function. However, since \(\xi_{-1}=O(t)\), the resulting correction to the analytically continued momentum is \(O(t)\), and hence the correction to the constrained value of \(\xi_{-1}\) is \(O(t^2)\). Since the unstable-mode contribution to the action is quadratic in \(\xi_{-1}\), this affects the exponent only at \(O(t^3)\), leaving the retained Gaussian term in the time steepest-descent approximation unchanged.}
\begin{align}
k_\mathrm{mat}Z_\mathrm{r} &= \frac{\mathcal N_M}{2(2\pi\hbar)^M}\int_{-\infty}^\infty\!dt\int\!d{\bf P}
\int_{J>0}d\boldsymbol\xi'{J\over K}\,e^{-{\bf P}^2\beta/2m}\nonumber\\
&\times e^{-m|\eta_{-1}|^2K^2t^2\beta(1-iL/Jm)^2/8}e^{-\beta A_M(\boldsymbol\xi')}\nonumber\\
&\times \left[{\dot\xi_{-1}}^2 + K^2\left(1-i{L\over Jm}\right)^2\right] + \dots.
\end{align}
Finally, integrating by steepest descent over $t$ and $L$, integrating over the other ${\bf P}$ variables, and recalling that the imaginary parts of the integral cancel out through $\tau$-inversion symmetry, we obtain
\begin{align}
k_{\mathrm{mat}}
\overset{\mathrm{SD}}{\simeq}k_{\mathrm{MQI}},\end{align}
where 
\begin{align}\label{kMQI}
k_{\mathrm{MQI}}Z_{\mathrm r}&=\lim_{M\to\infty}\sqrt{\frac{2\pi}{\beta m}}
\frac{\mathcal N_M}{|\eta_{-1}|}
\left(\frac{m}{2\pi\beta\hbar^2}\right)^{M/2}
\nonumber\\
&\times\int_{J>0}d\boldsymbol\xi'J\,
e^{-\beta A_M(\boldsymbol\xi')}
\end{align}
is the Matsubara quantum instanton (MQI) rate, the main result of this article.
 
\section{Analysis and numerical tests}\label{sec:analysis}

\subsection{Relation to RP-TST}

Rewriting \eqn{matst} in curvilinear coordinates with $f=\xi_{-1}$ and integrating out ${\bf P}$ and $\tau_0$, we obtain
\begin{align}\label{xirptst}
k_{\text{RP-TST}}Z_{\mathrm r}
={}&\lim_{M\to\infty}
\frac{\beta\hbar\mathcal N_M}{\sqrt{2\pi\beta m}}
\left(\frac{m}{2\pi\beta\hbar^2}\right)^{M/2}
\nonumber\\
&\times\int_{J>0}d\boldsymbol\xi'\,
K({\bm \xi}')\,
e^{-\beta A_M(\boldsymbol\xi')}.
\end{align}
Comparison with \eqn{kMQI} shows that
\begin{equation}
\label{scale1}
k_\text{MQI} \approx \alpha k_\text{RP-TST},
\end{equation}
where the approximate equality arises from \eqn{kjb}. At crossover (where $K=J$),
\begin{equation}
\label{scale2}
k_\text{MQI}=  k_\text{RP-TST}.%
\end{equation}
This relation is encouraging, as instead of diverging at crossover (as standard instanton theory does), $k_\text{MQI}$ matches  \(k_{\text{RP-TST}}\), which typically gives a good estimate of the exact quantum rate at this temperature. 

Despite matching at crossover, RP-TST and MQI estimate the flux in completely different ways: RP-TST evaluates the instantaneous flux through $\xi_{-1}$, whereas MQI evaluates the correlation between the fluxes through the orthogonal surfaces $f_+$ and $f_-$. This difference remains at crossover, where $\xi_{-1}=Q_0$ and
\begin{equation}
f_{\pm} = Q_0 \pm Q_{-1}.%
\end{equation}

In the absence of the Matsubara phase, the orthogonality of $f_+$ and $f_-$ would cause the flux autocorrelation function to vanish at $t=0$. However, the phase introduces correlations between $F_+$ and $F_-$, ensuring that the contributions from $\dot\xi_{-1}$ and $\dot y$ cancel only partially. In other words, $k_\mathrm{MQI}$ would be zero were it not for the quantum Boltzmann statistics embodied in the Matsubara phase $\theta_M$.

\subsection{Emergence of instanton theory}\label{sec:emergence}

\begin{figure}[t]
    \centering
    \includegraphics[width=\columnwidth]{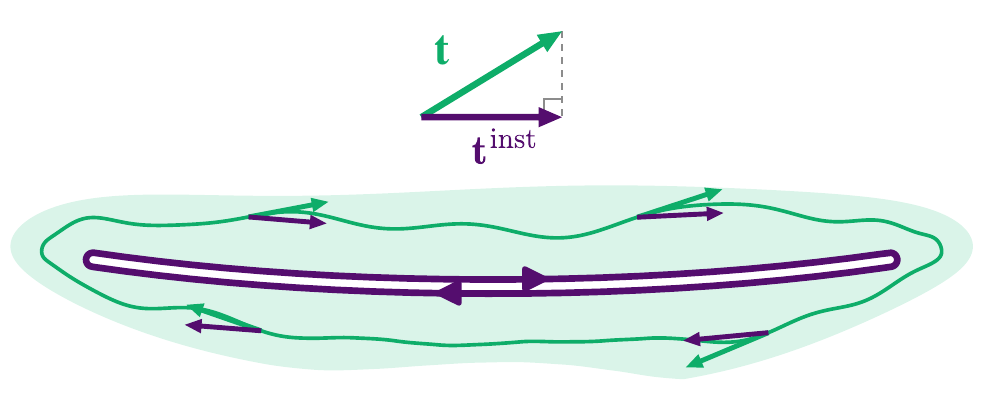}
    \caption{Schematic illustration of the projection of the tangent vector $\mathbf t$ of a fluctuating Feynman path (green) onto the tangent vector $\mathbf{t}^{\mathrm{inst}}$ of the reference instanton (purple). The shaded region represents the ensemble of fluctuations around the instanton. This projection determines the imaginary flux $iJ$ entering the MQI rate expression.}
    \label{fig:instfig}
\end{figure}

The central role of $\theta_M$ becomes clearer after the analytic continuation step of \eqn{ltoj}, which acts as a bridge between the `path-integral dynamics' and `instanton' pictures of rate theory. In the former, the fluxes are real and orthogonal to the dividing surfaces $f_+$ and $f_-$, which separate reactants from products. In the latter, the dominant flux $iJ$ is imaginary (within the steepest-descent approximations in $t$ and $L$), and represents the projection of the `circulatory' flux of each Feynman loop along its tangent vector $\mathbf t$ onto the instanton tangent vector $\mathbf t^\mathrm{inst}$; see Fig.~\ref{fig:instfig}. Under a further steepest-descent approximation in $\boldsymbol\xi'$, this flux reduces to the flux around the instanton, giving 
\begin{equation}
k_\text{MQI} \overset{\text{full SD}}{\simeq} k_\text{inst}.
\end{equation}
Thus the familiar picture of a classical trajectory following the instanton orbit in imaginary time, used in semiclassical derivations of standard instanton theory, emerges naturally through the analytical continuation of $\theta_M$. Unlike in standard instanton theory, however, the  instanton orbit remains embedded in the surrounding anharmonic fluctuations in $\boldsymbol\xi'$.

The analytic continuation of $\theta_M$ also elucidates the `Im $F$' derivation of instanton theory. In this heuristic approach, the instanton rate is related to the imaginary part of the free energy $F=-\beta^{-1}\ln Z_\mathrm{tot}$, where $Z_\mathrm{tot}$ is the partition function of the entire reactive system. Assuming that the imaginary part of $Z_\mathrm{tot}$ is small, this gives
\begin{align}\label{imf}
k Z_\mathrm{r} \approx {2\over \beta\hbar} \mathrm{Im} Z_\mathrm{tot},
\end{align}
with
\begin{align}\label{ztot}
Z_\mathrm{tot}
={}&\lim_{M\to\infty}
\mathcal N_M\beta\hbar
\left(\frac{m}{2\pi\beta\hbar^2}\right)^{M/2}
\nonumber\\
&\times\int_{J>0}d\boldsymbol\xi\,
J({\bm \xi})\,
e^{-\beta A_M(\boldsymbol\xi)}.
\end{align}
Clearly, the integral defining $Z_\mathrm{tot}$ is divergent, but the (heuristic) trick employed in the Im $F$ approach is to analytically continue
\begin{align}
\xi_{-1} &\to i\xi_{-1}
\end{align}
to make $Z_\mathrm{tot}$ finite and imaginary; in addition, the integration range of $\xi_{-1}$ is restricted to $[0,\infty)$. Usually, this procedure is applied within a full steepest-descent treatment of the $\boldsymbol\xi$ variables, which yields $k_\mathrm{inst}$. However, if we apply it to \eqn{ztot} with steepest descent in only $\xi_{-1}$, expanding $A_M$ using \eqn{amxi}, we obtain  $k_\mathrm{MQI}$! This shows that Im $F$  continues to work beyond full steepest descent, essentially because the $\xi_{-1} \to i\xi_{-1}$ step is a heuristic shortcut to the analytical continuation of $\theta_M$ in MQI.\footnote{To avoid confusion, note that these two uses of analytic continuation are mathematically very different. In MQI, analytic continuation is a standard contour-integration technique that transforms the integrand without changing the integral which is real and finite. In the Im $F$ premise, the analytic continuation transforms a divergent real integral into a finite imaginary integral.} However, it is easy to verify that the terms resulting from these two analytical continuations will not match beyond steepest descent in $\xi_{-1}$. Thus, whereas steepest descent in $\xi_{-1}$ is optional in the MQI derivation, it appears to be essential for Im $F$ to work. This is consistent with the finding that free-energy instanton theory,\cite{mills_generalized_1997} a free-energy-based extension to Im $F$, does not systematically improve upon RP-TST.\cite{zhang_which_2014}

\subsection{Validity of the approximations used}\label{sec:validity}

The derivation of Sec.~\ref{sec:mqi} relies on four approximations: steepest descent in $\xi_{-1}$, $t$ and $L$, and the use of the approximate dividing surfaces $f_\pm$ of \eqn{fpmap}. As mentioned above, the steepest descent in $\xi_{-1}$ is not essential and could be relaxed to account for anharmonic coupling between $\xi_{-1}$ and $\boldsymbol\xi'$ away from the instanton. The other three approximations are essential to the present derivation, but their validity is controlled by the same dimensionless factor,
\begin{align}
\Gamma &= m\beta J^2,
\end{align}
which appears in the Gaussian in $t$, where it scales the characteristic timescale $|\eta_{-1}|^{-1}$ by $\sqrt{\Gamma}$ and as a factor of $\Gamma^{-1}$ in the neglected $L^2$ term. The factor $\sqrt{\Gamma}$ also measures the imaginary velocity $iJ$ relative to the thermal velocities along other normalised directions in Matsubara space. When $\Gamma$ is large, we can therefore justify the steepest-descent approximations in $t$ and $L$, and the choice of $f_\pm$ in \eqn{fpmap}, since the sinusoidal $\omega_1\tau_0$ dependence of these surfaces ensures that they capture the dominant flux circulating around the instanton orbit.

 When tunnelling is sufficiently `deep', the instanton stretches far to either side of the barrier, causing the surrounding paths to fluctuate around it. In this limit, $\Gamma\simeq m\beta S_0$ is expected to be large. This temperature range corresponds to the regime in which standard instanton theory works well, and we can therefore expect $k_\mathrm{MQI}$ to improve upon it by giving a more accurate account of the fluctuations around the instanton. At smaller $\beta$, however, especially on approaching crossover, we cannot expect these conditions to hold a priori. We will test them numerically in Sec.~\ref{sec:num1d}.
 Note, however, that although $S_0$ tends to zero at crossover, $\Gamma$ does not, in general, tend to zero, owing to the fluctuations around the instanton.

\subsection{Numerical Tests}\label{sec:num1d}

\subsubsection{Monte Carlo method}

ChatGPT (OpenAI) was used to assist in developing the computer codes used in the numerical calculations.

Since \eqnn{kMQI}{xirptst} are static averages in path-integral space, we can evaluate them numerically in the non-smooth `ring-polymer' space $\mathbf q$ using Monte Carlo. The first step is to locate an instanton saddle-point on the ring-polymer action
\begin{align}
A_P({\bf q}) ={1\over P}\sum_{j=1}^P\left[ V(q_j) +{mP^2(q_{j+1}-q_j)^2\over 2(\beta\hbar)^2} \right].
\end{align}
This saddle defines the instanton reference geometry ${\bf Q}^{\mathrm{inst}}$ at $\tau_0=0$, and the Hessian normal modes ${\bf X}\equiv X_1,\dots,X_{P-2}$ give the corresponding $\xi_j$.  The MQI rate is then obtained from
 \begin{align}\label{sam}
k_\mathrm{MQI}Z_\mathrm{r} &\approx \sqrt{\frac{2\pi}{\beta m}}
\frac{1}{|\eta_{-1}|}
\left(\frac{m}{2\pi\beta\hbar^2}\right)^{P/2}\nonumber\\
&\times Z_\mathrm{G}{\left\langle J_+e^{-\beta (A_P-A_\mathrm{harm})}  \right\rangle_{{\bm \xi}'}},
\end{align}
where 
 \begin{align}
J_+({\bm \xi}') &= J({\bm \xi}')h[J({\bm \xi}')]\\
A_\mathrm{harm}({\bm \xi}')&={m\over 2}\sum_{l=1}^{P-2} \eta_l^2 \xi_l^2,
\end{align}
and $\langle\dots\rangle_{{\bm \xi}'}$ denotes the average over a set of $N_\mathrm{G}$ Gaussian random variates drawn from $\exp(-\beta A_\mathrm{harm})/Z_\mathrm{G}$, where
\begin{align*}
Z_\mathrm{G}&=\int d\boldsymbol\xi'\,e^{-\beta A_\mathrm{harm}(\boldsymbol\xi')}
=\prod_{l=1}^{P-2}\sqrt{\frac{2\pi}{\beta m\eta_l^2}}
\end{align*}
is the Gaussian normalisation integral. The RP-TST rate can be obtained similarly. 

\begin{figure*}[t]
  \centering
  \includegraphics[width=\textwidth]{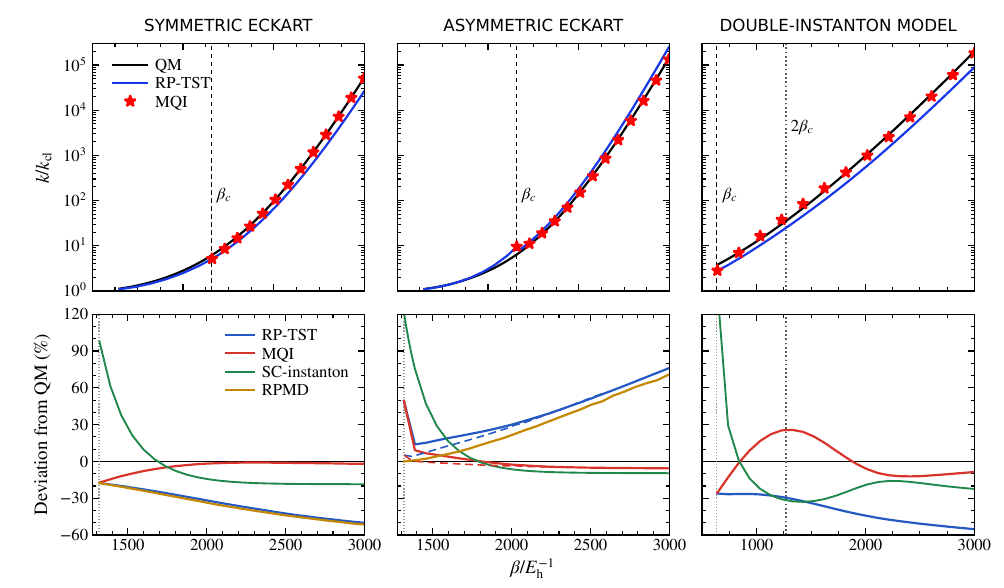}
  \caption{Comparison of the MQI, RP-TST and exact quantum rates,
  divided by the classical rate (upper panels), for the symmetric
  and asymmetric Eckart barriers and the double-instanton model barrier.
  The lower panels show the percentage deviations from the exact quantum
  rates for MQI, RP-TST and standard semiclassical instanton theory,
  and, for the Eckart barriers, RPMD; the dashed lines for the asymmetric
  Eckart barrier show the optimised RP-TST rates and the corresponding
  MQI estimates. The vertical lines indicate the first crossover ($\beta_c$)
  and, for the double-instanton model, the second crossover ($2\beta_c$).}
  \label{fig:1d-rates-errors}
\end{figure*}

\subsubsection{Results and discussion}

We have applied this approach to symmetric and asymmetric versions of the Eckart barrier potential
\begin{equation}
V(x)=\frac{A}{1+\exp(-2x/a)}
+\frac{B}{\cosh^2(x/a)},
\end{equation}
using the parameters of ref.~\onlinecite{richardson_ring-polymer_2009}.\footnote{The parameters $(A,B,a)$= $(0,B_0,a_0)$ and $(-3B_0,\tfrac94 B_0, \tfrac43 a_0)$ respectively, with $B_0=12/\beta_c$, $a_0 =\hbar\sqrt{6\beta_c/m}/\pi$ and $m=1836$ a.u.} 
We covered the range $\beta\simeq\beta_c$ to
$3000$~a.u., using $P=128$ beads, for which
the crossover occurs at $\beta_c\simeq1317.297$~a.u.
for both barriers. We also calculated the RP-TST rates, equivalent to centroid TST above crossover, using standard Cartesian PIMD.

With $N_\mathrm{G}=2\times10^6$, the  Monte Carlo standard errors were generally below 0.2$\%$, rising to approximately 0.7$\%$ for the asymmetric barrier near crossover. For the asymmetric barrier, the samples were found to include a small number (fewer than $25$ per simulation) of anomalously weighted geometries in the product region, each of which resembled a distorted `double instanton', crossing the barrier four times. Formally, it would be possible to eliminate these geometries by applying a suitable curvature to $\xi_{-1}$ at large distances from the instanton. However, this would yield the same numerical result as using the existing $\xi_{-1}$ while setting the contribution from each product geometry to the numerator of \eqn{sam} to zero, which is the approach we used here. 

The upper left and middle panels of Fig.~\ref{fig:1d-rates-errors} plot the resulting RP-TST and MQI rates as the
quantum--classical ratios $k/k_\mathrm{cl}$, in comparison with
the exact quantum results; the lower panels plot the percentage
deviations from the exact quantum rates. As expected from
\eqnn{scale1}{scale2}, the MQI and RP-TST rates coincide at crossover,
where $\alpha=1$, after which the MQI rates increase relative
to RP-TST for the symmetric barrier and decrease for the
asymmetric barrier. These differences bring the MQI rates
into much closer agreement with the exact quantum results,
reducing the RP-TST errors at $\beta=2993$~a.u. from
$49.9\%$ to $1.9\%$ for the symmetric barrier, and from
$75.9\%$ to $5.6\%$ for the asymmetric barrier. The simple
scaling relation of \eqn{scale1} is found to be an excellent
approximation, since $B_{-1}$ has only a minor effect,
increasing the RP-TST rate by at most $1.3\%$ for the
symmetric barrier (at $\beta=1948$~a.u.), and by
less than $0.05\%$ for the asymmetric barrier.

The lower left and middle panels of Fig.~\ref{fig:1d-rates-errors} show that the MQI rates are also consistently
closer to the exact quantum rates than standard instanton
theory, except where the errors in the instanton rates
fortuitously cross zero. As expected, the improvement
provided by MQI is greatest near crossover, where $A_P$
becomes strongly anharmonic as the classical and instanton
saddles coalesce.

A remnant of this anharmonicity near crossover does,
however, survive in the MQI results for the asymmetric
barrier, as the `blip' near $\beta=\beta_c$ visible in
the middle panels of Fig.~\ref{fig:1d-rates-errors}. This feature arises because we have used
the non-optimised RP-TST rate, for which $\xi_{-1}$ changes
rapidly just below crossover for an asymmetric barrier,
mixing in the $Q_{\pm1}$ modes (which are forbidden by
symmetry for the symmetric barrier). In RP-TST, this blip
can be rigorously removed by optimising the position of
the dividing surface to maximise the free energy, giving
the dashed blue line in the lower middle panel of Fig.~\ref{fig:1d-rates-errors}.
We expect that a similar modification could be made to
MQI by relaxing the steepest-descent approximation in
$\xi_{-1}$, which would allow the inclusion of terms linear
in $\xi_{-1}$ for $\boldsymbol{\xi}'\ne0$. We leave such
a modification to future work, although the red dashed
line in the lower middle panel of Fig.~\ref{fig:1d-rates-errors}, obtained by multiplying the optimised
RP-TST rates by $\alpha$, give an indication of what the
results of such a calculation would look like.

  \begin{figure}
    \centering
    \includegraphics[width=0.75\linewidth]{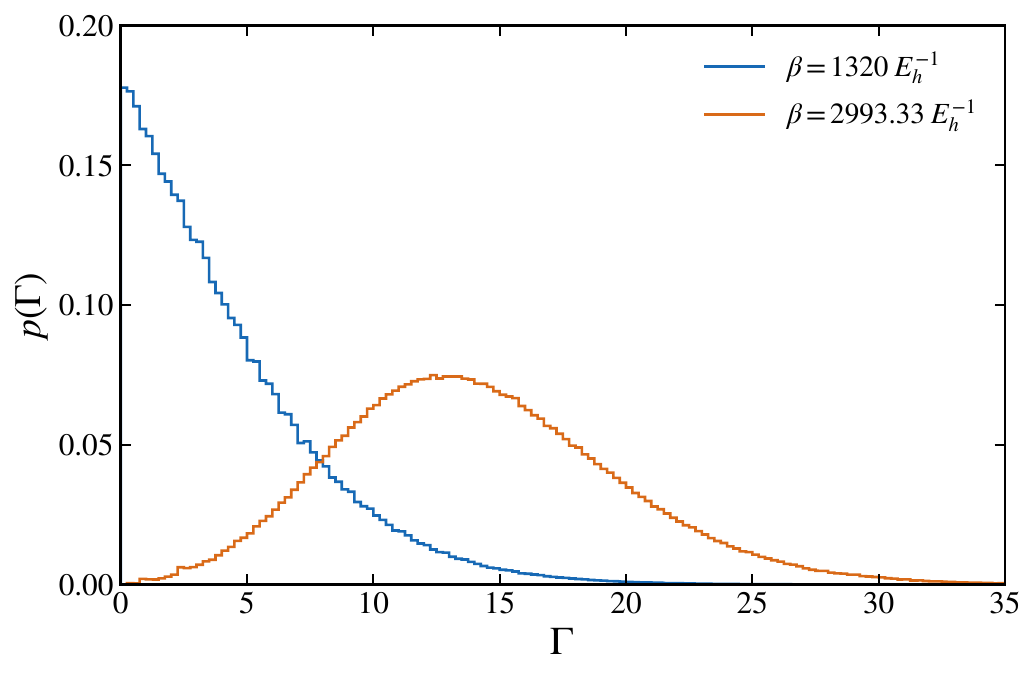}
    \caption{Distributions of the dimensionless parameter \(\Gamma=\beta mJ^2\) for the symmetric barrier at two values of \(\beta\).}
    \label{figgam}
    \end{figure}

As mentioned in Sec.~\ref{sec:validity}, the validity of the steepest-descent
approximations in $t$ and $L$, as well as that of the approximate
dividing surface, depends on the magnitude of the dimensionless
parameter $\Gamma$. Figure~\ref{figgam} plots the rate-weighted distributions
of $\Gamma$ for the symmetric barrier at the highest and lowest
values of $\beta$. Similar results were obtained for the asymmetric
barrier. At the higher value of $\beta$, the distribution is
concentrated around $\Gamma\simeq13$, consistent with the
Feynman loops fluctuating around a highly stretched instanton.
Near crossover, by contrast, the instanton has almost collapsed
to a point. Even so, a large majority ($82.8\%$) of the
rate-weighted configurations have $\Gamma>1$ at this temperature.
These results do not guarantee the validity of the
steepest-descent approximations (and one can readily envisage
dynamical processes occurring at $t>0$ that could cause them
to fail). Nevertheless, they suggest that, in the absence
of such processes, the steepest-descent approximations in
$t$ and $L$ are reasonably well justified even near to crossover, and that they become increasingly accurate as $\beta$ increases.

In addition to the symmetric and asymmetric Eckart barriers, we
considered a third one-dimensional potential, constructed such that
the action of the double instanton at the second crossover
($\beta=2\beta_c$) is close to that of the single instanton. The
potential is given by
\begin{equation}
 V(q)=V_0(1-u)^3(1+c_1u+c_2u^2+c_3u^3),
 \label{eq:double-instanton-model}
\end{equation}
where
\begin{equation}
 u=\frac{q^2}{q^2+b^2},
\end{equation}
and $V_0=0.006462130\,E_{\rm h}$, $b=0.4319316\,a_0$,
$c_1=0.4027004$, $c_2=-2.0477328$, and $c_3=12.1595995$.
We used a particle mass of $1837.152645\,m_e$, giving a crossover
temperature of $497.36\,{\rm K}$. At the second crossover, the
action of the nascent double instanton exceeds that of the single
instanton by only $1.77\hbar$. Although this potential is rather
artificial, fluctuations in the additional degrees of freedom of
multidimensional systems can facilitate the formation of
low-action, double-instanton-like geometries (as discussed below).
The rates (right-hand panels of Fig.~\ref{fig:1d-rates-errors}) were calculated as described above,
using $P=512$ beads and $N_\mathrm{G}=2.8\times10^6$ Gaussian samples
at each of 25 values of $\beta$ from 640 to 3000 a.u.

The small action difference and the softening of the second Matsubara
harmonic around $\beta=2\beta_c$ favour the formation of paths that
cross the barrier four times or more (`four-crossers'). Although such
paths tend to have relatively small values of $J$ (which reduces their
contribution to the MQI rate), they are sufficiently numerous to account
for about 28\% of the MQI numerator in this temperature region, where MQI
overestimates the exact quantum rate by about 26\%.
The crossings were counted after retaining only the centroid and the
first three Fourier harmonics of each path.
As $\beta$ is increased further, the contribution from four-crossers
decreases (to about 7\% at $\beta=3000\,E_{\rm h}^{-1}$), and the
accuracy of MQI improves. These results suggest that double-instanton-like
fluctuations reduce the accuracy of the approximations made in deriving
MQI. However, the classification of paths according to their number
of barrier crossings depends on the number of Fourier modes retained,
and we found no unambiguous way of distinguishing double-instanton-like
paths from fluctuations around the single instanton. We therefore
made no attempt to exclude such geometries from the calculations.

\section{Generalisation to multiple dimensions}
\label{sec:multidimensional}
\subsection{Multidimensional MQI}

The generalisation to multiple dimensions is straightforward. Here we consider a fully dimensional bimolecular reaction, A + B $\to$ C + D, involving $N$ atoms. For an instanton with a nonlinear geometry, its Hessian has seven zero-frequency modes, corresponding to $\tau_0$, three overall rotations and three overall translations; a linear instanton geometry has one fewer rotational mode. The translations are easily removed by fixing the centre of mass. The multidimensional analogue of \eqn{curvi} can thus be written
\begin{equation}
 \mathbf Q_n=\mathbf R(\boldsymbol\Omega)
 \left[\mathbf Q_n^{\rm inst}(\tau_0)
       +\sum_{l\notin \mathrm{O}}\mathbf c_n^{(l)}(\tau_0)\,\xi_l\right],
 \label{eq:multicoordinates}
\end{equation}
where $\mathbf Q_n$ is the vector of the $n$-th normal modes of the mass-weighted Cartesian coordinates of all $N$ atoms, and $\mathbf R(\boldsymbol\Omega)$ is the overall rotation matrix. As in one dimension, there is a unique unstable mode, $\xi_{-1}$, which is taken to be the reaction coordinate in RP-TST, and the zero-frequency modes are omitted from the sum over $l$ (as denoted by $l\notin\mathrm{O}$). The instanton normal-mode coordinates $\boldsymbol\xi$ are independent of the rotation angles $\boldsymbol\Omega$ and of $\tau_0$, while the coefficients $\mathbf c_n^{(l)}(\tau_0)$ are independent of $\boldsymbol\Omega$.

The definitions of $\mathbf R$ and of the body-fixed frame used to
embed $\mathbf Q^{\rm inst}$ need not be specified, since the
multidimensional $A_M$ and the multidimensional analogues of $J$ and
$K$ (which we denote by $\mathcal J$ and $\mathcal K$) are all
independent of $\boldsymbol\Omega$ and $\tau_0$. They can therefore
be evaluated with $\mathbf R$ taken to be the identity matrix.
To obtain $\mathcal J$ and $\mathcal K$, we require only a single reference instanton
geometry, $\mathbf Q_n^{\rm inst}$, and its Hessian eigenvectors
$\mathbf C_l=\mathbf c^{(l)}(0)$.

We first define the tangent vectors
\begin{equation}
 \begin{aligned}
 (\mathbf T_0)_{ni}&=-\omega_n\mathbf Q_{-n,i},\\
 (\mathbf T_\alpha)_{ni}&=\hat{\mathbf e}_\alpha\times
                                        \mathbf Q_{ni},\quad
                                        \alpha=1,\ldots,r,
 \end{aligned}
 \label{eq:multitangents}
\end{equation}
where $i$ labels the atoms,
\begin{equation}
r=
\begin{cases}
3, & \text{nonlinear geometry},\\
2, & \text{linear geometry}
\end{cases},
\end{equation}
and the cross product
acts on the three Cartesian components of each atom in turn.
Projecting these vectors onto the corresponding instanton
tangent vectors, represented by the normal modes $\mathbf C_0$
and $\mathbf C_\alpha$ ($\alpha=1,\ldots,r$), gives
\begin{equation}
 A_{ab}=\mathbf C_a\cdot\mathbf T_b,
 \qquad a,b=0,\ldots,r,
 \label{eq:multiA}
\end{equation}
which generalises the projections onto the instanton tangent
vector appearing in the one-dimensional $S$ of \eqn{Sdef}. Similarly, projection onto the unstable mode
$\mathbf C_{-1}$ gives
\begin{equation}
 b_a=\mathbf C_{-1}\cdot\mathbf T_a,
 \qquad a=0,\ldots,r,
 \label{eq:multib}
\end{equation}
which generalises the quantity $B_{-1}$ of \eqn{bdef}.
Taking partial derivatives of \eqn{eq:multicoordinates}, one can then show
that the multidimensional generalisations of $J$ and $K$ are
\begin{subequations}\label{eq:multiJK}
 \begin{align}
 \mathcal J(\boldsymbol\xi)&=\det\mathbf A,\\
 \mathcal K(\boldsymbol\xi)&=
 \sqrt{\det(\mathbf A^T\mathbf A+\mathbf b^T\mathbf b)}.
 \end{align}
\end{subequations}
Like $B_{-1}$, $\mathbf b=0$ at the instanton,
where $\mathcal K=\mathcal J$, and is expected to remain small
elsewhere.

The resulting MQI and RP-TST rates are
\begin{align}\label{MQImult}
k_{\mathrm{MQI}}z_r
&=\frac{\omega_1}{|\eta_{-1}|}
\mathcal C_M
\int_{\mathcal J>0}d\boldsymbol\xi'\,
\mathcal J(\boldsymbol\xi')
e^{-\beta A_M(\boldsymbol\xi')},
\end{align}
and
\begin{align}\label{RPmult}
k_{\text{RP-TST}}z_r
&=\mathcal C_M
\int_{\mathcal J>0}d\boldsymbol\xi'\,
\mathcal K(\boldsymbol\xi')
e^{-\beta A_M(\boldsymbol\xi')},
\end{align}
where
\begin{equation}
\mathcal C_M=
\frac{2^r\pi^{r-1}\beta\hbar m_{\mathrm{tot}}^{3/2}}
{\sqrt{2\pi\beta}}\,
(\mathcal N_M)^{3N},
\end{equation}
and $m_{\mathrm{tot}}$ is the total mass of the reacting system. The reactant partition function is
\begin{equation}
z_r=\frac{Z_A Z_B}{V^2},
\end{equation}
with $Z_A$ and $Z_B$ denoting the partition functions of
reactants A and B, respectively.
\footnote{In deriving MQI in multiple dimensions, the factor
$K$ in the one-dimensional dividing surfaces $f_\pm$ is
replaced by
$\displaystyle
\protect\widetilde{K} =
\sqrt{{
1+\mathbf b(\mathbf A^T\mathbf A)^{-1}\mathbf b^T
}/{
[(\mathbf A^T\mathbf A)^{-1}]_{00}
}}$,
which ensures that the fluxes through $f_\pm$ are orthogonal
at $t=0$, as in the one-dimensional case. Since this factor
cancels in the derivation of \eqn{MQImult}, it need not be
calculated.}

For a molecular reactant A or B, the partition function can
be expressed using curvilinear coordinates analogous to
those of \eqn{eq:multicoordinates}, with the instanton replaced by the
equilibrium reactant geometry, for which only the centroid
Matsubara mode is nonzero. After eliminating the overall
translations, the coordinate transformation involves only
the rotational zero modes, giving
\begin{equation}
\begin{aligned}
\frac{Z_i}{V}&=2^{r_i}\pi^{r_i-1}
m_{i,\mathrm{tot}}^{3/2}
\left(\mathcal N_M\right)^{3N_i}\\
&\quad\times
\int_{\mathcal J_i>0}d\boldsymbol\xi\,
\mathcal J_i(\boldsymbol\xi)
e^{-\beta A_M^{(i)}(\boldsymbol\xi)},
\end{aligned}
\end{equation}
where $i$ denotes A or B, and $\mathcal J_i$ is obtained
from the rotational part of the overlap matrix $\mathbf A$
defined above.

\subsection{Application to H+H$_2$ and H+CH$_4$}

We have tested the above expressions numerically for the
full-dimensional H + H$_2$ and H + CH$_4$ reactions.
As in the one-dimensional calculations of Sec.~\ref{sec:num1d},
we evaluated the integrals in ring-polymer space.
The first step in each calculation was to locate an instanton geometry
on $A_P$ and obtain its Hessian eigenvectors $\mathbf C_l$.
Good approximate results were obtained by direct Gaussian sampling
about the instanton, as in one dimension (see \eqn{sam}), but the Monte
Carlo statistics were poor in some cases. In the production runs, we
therefore evaluated the integrals by thermodynamic integration between
$A_{\rm harm}$ and $A_P$. For computational efficiency, $A_{\rm harm}$
was constructed using the mass-weighted molecular Hessian at the
classical saddle point, replacing its eigenvalues by their absolute
values (with a lower bound of $10^{-6}$ a.u.). Both the harmonic potential
and ring-polymer spring terms were expressed in terms of displacements
from the instanton, allowing the Gaussian sampling to be carried out
efficiently in Fourier space. The constraints $\xi_{-1}=0$ and $\tau_0=0$ were imposed by conditioning the Gaussian distribution such that the displacements were orthogonal to $\mathbf C_{-1}$ and $\mathbf C_0$, respectively, with the rotational and translational constraints imposed similarly.
We defined
\begin{equation}
A_\lambda=A_{\mathrm{harm}}
+\lambda(A_P-A_{\mathrm{harm}}),
\end{equation}
and evaluated the free-energy difference as
\begin{equation}
\Delta F \simeq
\sum_{j=1}^{N_\lambda}w_j
\left\langle A_P-A_{\mathrm{harm}}\right\rangle_{\lambda_j},
\end{equation}
where $\lambda_j$ and $w_j$ are Gauss--Legendre quadrature
points and weights, and the averages include the
appropriate Jacobian factors, namely
$\mathcal J h(\mathcal J)$ for MQI and
$\mathcal K h(\mathcal J)$ for RP-TST.
The reference integrals at $\lambda=0$ were evaluated
analytically for the harmonic Gaussian part, with
the corresponding Jacobian averages obtained by direct
Gaussian sampling. For $\lambda\ne 0$, the integrals
were sampled using preconditioned Crank--Nicolson
(pCN) Metropolis Monte Carlo,\cite{cotter_mcmc_2013} with proposal parameter
$\epsilon$. For the reactant partition functions, we followed the analogous procedure, with $A_{\rm harm}$ 
constructed instead about the equilibrium reactant geometry.

\subsubsection{H + CH$_4$}

Accurate full-dimensional quantum rate calculations for this reaction were pioneered by Wu, Werner and Manthe.\cite{wu_first-principles_2004}

We carried out the H + CH$_4$ calculations on the permutationally invariant polynomial neural network (PIP-NN) potential\cite{li_permutationally_2015} at
300 and 250 K, using $P=128$ beads and 13-point Gauss--Legendre quadrature.
The pCN proposal parameters were $\epsilon=0.16,0.32$ for the numerator
and $0.70$ for the reactant partition function. At each quadrature point,
we used $10^4$ equilibration steps and $6\times10^4$ and $10^5$ production
steps for the numerator and reactant integrals, respectively. The
one-standard-error uncertainties were estimated from seven independent
runs at each temperature, combining the numerator and reactant
contributions in quadrature.

\begin{figure}
  \centering
  \includegraphics[width=\columnwidth]{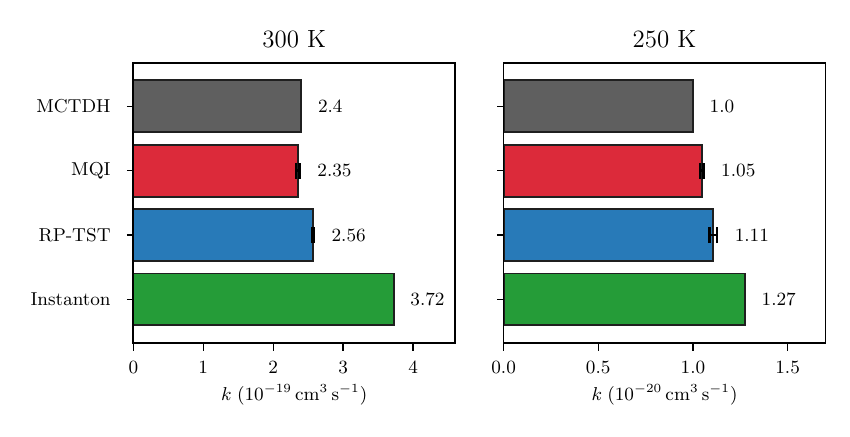}
  \caption{Reaction rates for the full-dimensional H + CH$_4$
  reaction on the PIP-NN potential energy surface, calculated using
  MQI, RP-TST and standard instanton theory as described in
  Sec.~\ref{sec:multidimensional}, compared with the benchmark MCTDH results of ref.~\onlinecite{laude_calculations_2020}.}
  \label{fig:CH5-rates}
\end{figure}

Figure~\ref{fig:CH5-rates} shows that at both temperatures the MQI rates
are in excellent agreement with the benchmark MCTDH results, improving
on both RP-TST and standard instanton theory, without any optimisation
of the dividing surface.

\subsubsection{H + H$_2$}

The H + H$_2$ calculations were carried out on the BKMP2 potential\cite{boothroyd_refined_1996} at
300 and 200 K, using the same numerical parameters as for H + CH$_4$,
except that $P=256$ and $512$ beads were used, respectively. At 200 K,
we made a further seven independent runs, increasing the number of
equilibration steps to $2\times10^4$ and the numbers of production
steps for the numerator and reactant integrals to $1.2\times10^5$ and
$3\times10^5$, respectively. The rates and their standard errors at
200 K were obtained from all fourteen independent runs, with equal
weight given to each run.

\begin{figure}
  \centering
  \includegraphics[width=\columnwidth]{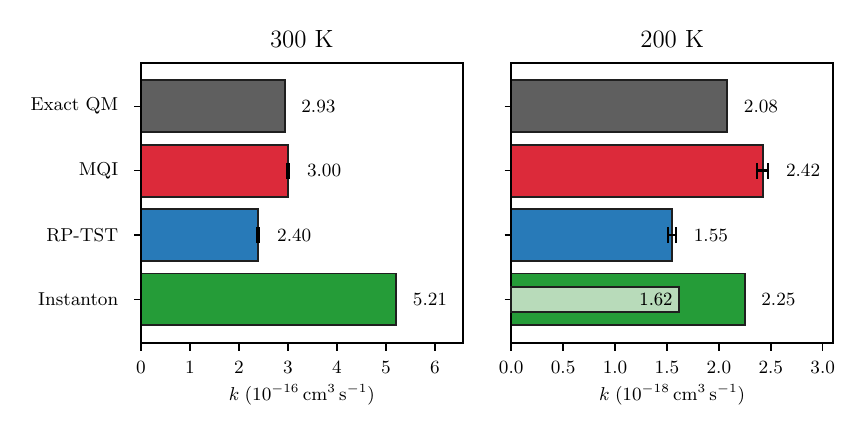}
  \caption{Reaction rates for the full-dimensional H + H$_2$
  reaction on the BKMP2 potential energy surface, calculated using
  MQI, RP-TST and standard instanton theory as described in
  Sec.~\ref{sec:multidimensional}, compared with the benchmark quantum scattering results
  of ref.~\onlinecite{suleimanov_ring_2013}. The pale green bar at 200 K shows the instanton rate
  obtained on replacing the harmonic reactant partition function
  by its anharmonic counterpart.}
  \label{fig:HHH-rates}
\end{figure}

The MQI rate at 300 K is again in excellent agreement with the exact
quantum rate,\cite{suleimanov_ring_2013} but at 200 K, MQI overestimates the latter by 16.4\%
[Fig.~\ref{fig:HHH-rates}]. At 200 K the standard instanton rate
benefits considerably from cancellation of errors between the
numerator and reactant partition function. Replacing the harmonic
reactant partition function by its anharmonic counterpart (pale green
bar) reduces the instanton rate from 8\% above to 22\% below the exact
rate. Such cancellation of errors is less likely to be effective for both the forward and reverse rates when the reactants and products differ substantially in anharmonicity.

As in the double-instanton model of Fig.~\ref{fig:1d-rates-errors},
we found a large number of four-crossers in the H + H$_2$ ensemble at
200 K. Although this temperature is above the nominal second crossover
($T_c/2$), fluctuations in the transverse coordinates can soften the
curvature of $A_P$ associated with the second Fourier harmonic of the
reactive coordinate,
favouring the formation of low-action, double-instanton-like geometries.
Such fluctuations may account for part of the enhancement of the MQI
numerator at 200 K. However, as in one dimension, we found no
unambiguous way of distinguishing these geometries from other
fluctuations about the instanton, and it is unclear to what extent they
account for the error in the MQI rate.

\section{Conclusions and future directions}\label{sec:conclusions}

Starting from Matsubara dynamics,\cite{hele_boltzmann-conserving_2015} we have derived a quantum transition-state theory
(MQI) which combines the advantages of RP-TST and semiclassical instanton
theory.
The method goes beyond the quantum instanton
approach of Miller and coworkers,\cite{miller_quantum_2003,ceotto_quantum_2005} as the dividing surfaces are formulated in  Matsubara space, which overcomes the difficulties with asymmetric barriers
and provides insight into how flux around the instanton orbit emerges from
quantum dynamics.

The key step in the derivation is the analytic continuation of the
Matsubara phase, which converts real flux from reactants to products
into imaginary flux circulating around the instanton. This explains
why the rather mysterious `Im $F$'
procedure\cite{langer_statistical_1969,callan_fate_1977} works and allows
us to incorporate anharmonic fluctuations around the instanton
nonperturbatively into instanton theory. The resulting MQI rate reduces
to the RP-TST rate at crossover, thereby overcoming the crossover
problem of semiclassical instanton theory, while retaining the correct
semiclassical asymptotic behaviour that is absent in
RP-TST.\cite{richardson_ring-polymer_2009,lawrence_semiclassical_2024}
The numerical tests reported here, including those for the
full-dimensional H + H$_2$ and H + CH$_4$ reactions, demonstrate
the benefits of MQI over both these theories.

Nonetheless, there still remain a number of ways in which MQI could be further improved. In
particular, the steepest-descent approximation in $\xi_{-1}$ is not
essential to the derivation and could be relaxed, which might allow
the position of the dividing surface along $\xi_{-1}$ to be optimised
variationally for asymmetric barriers (see Sec.~\ref{sec:num1d}).
In addition, the improved accuracy of MQI has drawn attention to the
contributions of double-instanton-like paths, which are neglected
in standard instanton theory but sampled implicitly in RP-TST\@.
A better understanding of these contributions may enable us to
improve MQI further.

More generally, it should be straightforward to implement MQI for
gas-phase reactions in existing instanton and other path-integral codes,\cite{litman_ipi_2024} particularly when using Gaussian process regression to describe the potential energy
surface in the vicinity of the instanton.\cite{laude_ab_2018,fang_robust_2024}
This, together with the increasing availability of efficient
machine-learned potential energy surfaces, should allow MQI to be
tested on a much wider range of reactions. We would expect the
encouraging results obtained here for H + H$_2$ and H + CH$_4$ to carry
over to many other gas-phase or molecule--surface systems. However, like RP-TST and semiclassical
instanton theory, MQI neglects dynamical recrossing, which can be
important in heavy--light--heavy reactions. For such reactions, full
RPMD\cite{craig_chemical_2005,craig_refined_2005,suleimanov_chemical_2016}
(which accounts for recrossing, albeit approximately) may still prove
the most generally reliable approach. The same is likely to be true
in the liquid phase, where application of MQI would face the
additional challenge of multiple instantons. Finally, the ideas
developed here may be of use in developing nonadiabatic path-integral
rate theory.\cite{duke_mean_2016,shakib_ring-polymer_2017,lawrence_general_2020,zarotiadis_nonadiabatic_2025}

What surprised us most in carrying out this work was that the Matsubara
phase could be used to convert real reactive flux into imaginary
circulatory flux in path-integral space. This opens up the possibility
that instanton theory is just one of a much wider class of quantum rate
theories that can be derived in this way.

\begin{acknowledgments}
J.A.G. thanks the Hs.\ H.\ Günthard Foundation and the German Academic Scholarship Foundation which funded her undergraduate studies.
\end{acknowledgments}

\section*{Author Declarations}
\subsection*{Conflict of Interest}
The authors have no conflicts to disclose.

\subsection*{Author Contributions}
\textbf{J. Amira Geuther}: Conceptualization (equal); Investigation (lead); Formal analysis (lead); Writing -- original draft (equal); Writing -- review \& editing (equal).

\textbf{Jeremy O. Richardson}: Conceptualization (equal);  Formal analysis (supporting);  Writing -- review \& editing (supporting); Supervision (equal).

\textbf{Stuart C. Althorpe}: Conceptualization (equal); Investigation (supporting); Formal analysis (supporting); Writing -- original draft (equal); Writing -- review \& editing (equal); Supervision (equal).

\section*{Data Availability}
The data that support the findings of this study are available from the corresponding author upon reasonable request.

\bibliography{references,references-2}

\end{document}